%% file: main.tex
\pdfoutput=1
\documentclass[10pt,journal]{IEEEtran}
\input{setting-ieee}
\graphicspath{{./figs/}}

\begin{document}

\title{ScalePattern: Scalable Rule-Labeled Test Pattern Synthesis from Natural-Language Design Rules}

\author{
Zixiao~Wang,
Chaofan~Wang,
Yifan~Shi,
Tao~Wang,
Gaohua~Hu,\\
Qianmin~Yu,
Yibo~Lin,~\IEEEmembership{Member,~IEEE},
Tianshu~Hou$^\dagger$,
and Bei~Yu$^\dagger$,~\IEEEmembership{Fellow,~IEEE}%
\thanks{$^\dagger$Corresponding authors.}%
\thanks{Zixiao Wang is with The Hong Kong University of Science and Technology (Guangzhou), Guangzhou, China.}%
\thanks{Chaofan Wang, Yifan Shi, Tianshu Hou, and Bei Yu are with the Department of Computer Science and Engineering, The Chinese University of Hong Kong, Hong Kong SAR, China.}%
\thanks{Tao Wang, Gaohua Hu, and Qianmin Yu are with Huawei Technologies Co., Ltd., China.}%
\thanks{Yibo Lin is with the School of Integrated Circuits, Peking University, Beijing, China.}%
}

\maketitle
\thispagestyle{plain}
\pagestyle{plain}

\input{doc/0_abstract}
\input{doc/1_introduction}
\input{doc/2_preliminary}
\input{doc/3_method}
\input{doc/4_experiment}
\input{doc/5_conclusion}

\section*{Acknowledgment}
The authors acknowledge the use of Google Gemini for language polishing and editorial refinement during manuscript preparation. All technical content, experimental results, analyses, and conclusions were independently authored, verified, and approved by the authors, who take full responsibility for the accuracy and integrity of this work.

\bibliographystyle{IEEEtran}
\bibliography{reference}

\end{document}

%% file: setting-ieee.tex
\usepackage{amsmath,amssymb,amsfonts,amsthm,mathtools,mathrsfs}
\usepackage[mathcal]{eucal}
\usepackage{bm,bbm}
\usepackage{graphicx}
\usepackage{array,booktabs,multirow,threeparttable,tabularx}
\usepackage{xcolor,colortbl}
\usepackage{enumitem}
\usepackage[caption=false,font=footnotesize,subrefformat=parens]{subfig}
\usepackage{tikz}
\usetikzlibrary{positioning,calc,fit,arrows.meta,patterns,decorations.pathmorphing,shapes.geometric}
\usepackage{algorithm,algpseudocode}

\algrenewcommand\textproc{\texttt}
\usepackage{siunitx}
\usepackage{cite}
\usepackage[hyphens]{url}

\usepackage[bookmarks=false,hidelinks]{hyperref}
\usepackage{cleveref}
\Crefname{subfigure}{Fig.}{Figs.}
\Crefname{figure}{Fig.}{Figs.}
\Crefname{equation}{Eq.}{Eqs.}
\Crefname{table}{Table}{Tables}
\usepackage{balance}

\definecolor{CUHKorange}{RGB}{244,106,18}
\definecolor{CUHKblue}{RGB}{0,111,190}
\definecolor{CUHKgreen}{RGB}{0,127,128}
\definecolor{CUHKred}{RGB}{228,46,36}
\definecolor{CUHKyellow}{RGB}{198,148,34}
\definecolor{CUHKdark}{RGB}{114,44,114}
\definecolor{CUHKmiddle}{RGB}{144,44,144}

\newcommand{\tool}[1]{$\mathsf{#1}$}

\newcommand{\minisection}[1]{\par\smallskip\noindent\textbf{#1}.\enspace}

\theoremstyle{plain}

\theoremstyle{definition}
\newtheorem{mydefinition}{Definition}
\newtheorem{myproblem}{Problem}

%% file: doc/0_abstract.tex
\begin{abstract}
    Qualifying design rule checking decks against natural-language design rule manuals (DRMs) requires extensive rule-labeled \textsc{pass}/\textsc{violation} test libraries. Manually authoring these libraries is labor-intensive and error-prone, yet existing automated pattern generators struggle to generalize across heterogeneous rules. Direct large language model (LLM) scripting broadens rule coverage, but drifts from exact rule boundaries at scale, incurs high token cost, degrades on weaker models, and yields hard-to-audit code. To overcome these limitations, we propose \tool{ScalePattern}, a framework built around Symbolic Squish Pattern (SSP), a coordinate-free, human-auditable representation of multi-layer layout families. Guided by an offline DRM knowledge base and rule dependency graph, an LLM planner synthesizes and expands topologically diverse SSPs. Each SSP is then realized on the discrete database-unit (DBU) grid via exact integer constraint programming--satisfiability (CP-SAT), combining boundary-first slack minimization with geometric diversification at zero extra LLM cost. Across 179 ASAP7 7nm and 100 hard commercial 14nm rules, \tool{ScalePattern} sustains a 77.8\%--79.8\% zero-margin (0-DBU) boundary rate under Calibre on ASAP7 (vs.\ 28.5\% for direct frontier agents), expands physical diversity by $4.1\times$--$5.6\times$, cuts online token cost per verified layout by $7.4\times$--$12.7\times$, and enables a 35B open-weight model failing direct synthesis to export 177/179 rules.
\end{abstract}

\begin{IEEEkeywords}
Constraint programming, design rule checking, electronic design automation, large language models, layout pattern generation, symbolic layout.
\end{IEEEkeywords}

%% file: doc/1_introduction.tex
\section{Introduction}
\label{sec:intro}

Continued process scaling pushes semiconductor manufacturing toward lithographic and process limits, introducing increasingly complex manufacturability constraints and design-rule-violation challenges~\cite{tabery2017lithography,tantawy2015parameterized,liang2022drv,kahng2024tomography}.
Foundries document these constraints as natural-language rules in design rule manuals (DRMs), which electronic design automation (EDA) engineers translate into executable checks in design rule checking (DRC) decks~\cite{zhou2024e2echeck}.
Before such a deck can be trusted, each target check is typically evaluated and debugged against test layouts derived independently from the DRM with known expected outcomes~\cite{bhawnani2016verifying,alam2023drdebug}.
In industrial practice, however, constructing such rule-specific test libraries for a new DRM is still labor-intensive and relies heavily on expert-authored layout patterns~\cite{tantawy2015parameterized}.

\begin{figure}[t!]
    \centering
    \includegraphics[width=0.98\linewidth]{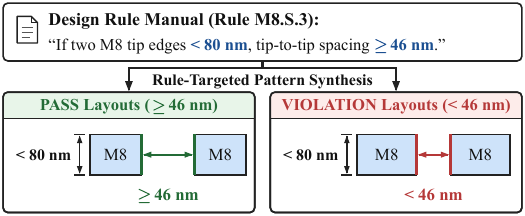}
    \caption{Rule-targeted test pattern synthesis from a natural-language DRM rule (ASAP7 M8.S.3) to labeled \textsc{pass} and \textsc{violation} layouts.}
    \label{fig:fingerprint}
\end{figure}

To reduce this manual effort, prior work has explored several approaches to automatic layout-pattern generation.
Early expert-authored approaches synthesize patterns by perturbing predefined geometric units, instantiating parameterized templates, or running schema-guided generators~\cite{reddy2018enhanced,reddy2021improving,tantawy2015parameterized,bhawnani2016verifying,kabeel2023qualification}.
Although simple and controllable, these approaches require substantial expert effort to redesign their units, templates, and geometric parameters for the rules in each new DRM.
Learning-based generative and active-sampling methods instead train on existing layout corpora to sample diverse synthetic patterns and hard corner cases~\cite{yang2019deepattern,zhang2020layout,wen2022layoutransformer,wang2023diffpattern,liu2023adversarial,mahmoud2024synthetic}.
Although these methods scale the number and diversity of generated patterns, they require representative training data and do not directly encode the geometric semantics of a selected natural-language rule.
Even methods equipped with explicit legalization or few-shot diffusion inpainting still require representative samples or human experts to identify and encode the relevant geometric constraints~\cite{wang2023diffpattern,wang2025diffpatternflex,zhou2025patternpaint}.
Conditional diffusion frameworks such as DRCGen~\cite{chang2026drcgen} inject targeted DRC violations using structured control hints and few-shot process design kit (PDK) adaptation, yet still rely on labeled violation samples rather than compiling arbitrary DRM rules into exact, paired passing and violating test layouts.

More recently, large language models (LLMs) have been applied across EDA and physical-verification workflows~\cite{wu2024chateda,pu2025rageda,chen2024llmhd,li2025llmsraf}, including layout-pattern customization, local design-rule-violation fixing, and DRC-checker synthesis~\cite{wang2024chatpattern,ho2026scale,chang2025drccoder,kim2026rule2drc}.
Motivated by their language understanding and code-generation capabilities, a natural strategy is to use LLM coding agents to directly script layout patterns from DRM text.
While strong models can produce small batches of valid layouts for individual rules, scaling direct script synthesis to full-deck qualification exposes four limitations: multi-pattern coordinate variation causes layouts to drift from exact rule boundaries on discrete manufacturing grids, per-layout token cost remains high even at modest quotas and grows linearly with library size, reliability degrades sharply on mid-tier and open-weight models, and ad-hoc generation scripts are opaque for engineers to inspect before signoff adoption.
Bridging this semantic-to-geometric gap therefore calls for a unified, coordinate-free, and human-auditable intermediate representation that translates heterogeneous natural-language rules into diverse geometric pattern families while delegating exact, grid-aligned GDS instantiation to a formal solver.

To address these limitations, we present \tool{ScalePattern}, a knowledge-grounded framework that compiles each target design rule into a diverse, labeled GDS pattern library covering both \textsc{pass} and \textsc{violation} polarities (\Cref{fig:fingerprint}).
At its core, \tool{ScalePattern} introduces Symbolic Squish Pattern (SSP), an LLM-friendly and visually auditable sequential representation that separates cross-layer layout topology from symbolic geometric constraints to describe a label-conditioned layout family without assigning physical coordinates.
Grounded in reusable offline priors comprising a structured DRM knowledge base and an automatically constructed rule dependency graph, a context-grounded LLM planner translates each target rule into SSP candidates and iteratively expands their topological diversity.
For exact physical realization, \tool{ScalePattern} formulates SSP instantiation as an exact integer Constraint Programming--Satisfiability (CP-SAT) optimization problem on the discrete GDS grid, locking boundary-proximate measurements before scaling physical variety locally via $L_1$ gap-target diversification at zero additional LLM cost.

Our main contributions are summarized as follows.
\begin{itemize}[leftmargin=*]
    \item We introduce SSP, an LLM-friendly, human-auditable sequential representation of cross-layer, label-conditioned layout families that decouples symbolic topology and geometric constraints from low-level physical coordinates.
    \item We construct reusable offline priors comprising a structured DRM knowledge base and a directed rule dependency graph, and pair them with a context-grounded LLM planner featuring recursive topology expansion to compile heterogeneous design rules into diverse SSPs.
    \item We formulate SSP instantiation as exact integer CP-SAT optimization on the discrete GDS grid, combining boundary-first slack minimization with local $L_1$ geometric diversification to scale boundary-proximate layouts at zero additional LLM token cost.
    \item We conduct comprehensive evaluations across 179 ASAP7 7nm rules and 100 hard commercial 14nm rules against direct coding-agent baselines and independent Calibre $\pm 1$ database-unit (DBU) boundary oracles, quantifying scale, boundary, cost, and auditability gains while surfacing practical insights on offline prior over-constraining.
\end{itemize}

The remainder of this paper is organized as follows.
\Cref{sec:pre} introduces layout pattern representations, discrete GDS legalization preliminaries, and the problem formulation.
\Cref{sec:method} presents the \tool{ScalePattern} framework, detailing the SSP representation, offline prior construction, context-grounded LLM planning, and exact integer CP-SAT realization.
\Cref{sec:experiment} reports experimental results, qualitative auditability analyses, ablation studies, and scaling evaluations across public and commercial PDKs.
Finally, \Cref{sec:conclusion} concludes the paper.

%% file: doc/2_preliminary.tex
\section{Preliminaries}
\label{sec:pre}
This section reviews layout pattern representations, geometric legalization on the discrete GDS grid, and our problem formulation.

\subsection{Layout Pattern Representations}
\label{subsec:squish-pattern}

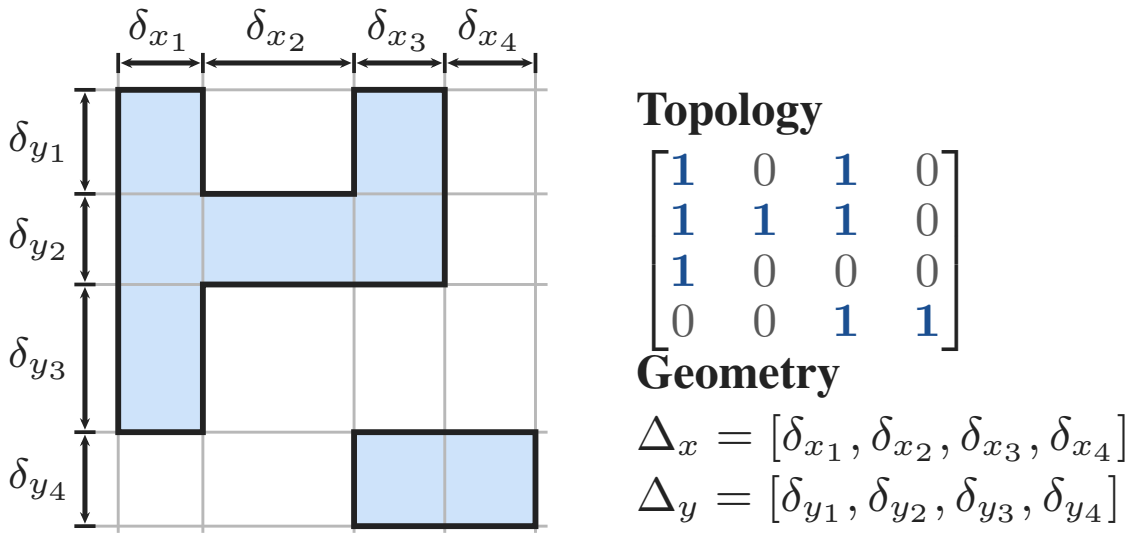
\begin{figure}[t]
    \centering
    \input{figs/squish_pattern}
    \caption{Classical Squish Pattern with topology matrix and interval vectors.}
    \label{fig:squish-pattern}
\end{figure}

\minisection{Classical Squish Pattern}
A Manhattan layout consists of axis-aligned rectilinear polygons.
The classical Squish Pattern~\cite{gennari2014topology} represents a single-layer layout losslessly using a binary topology matrix and two geometric interval vectors $\Delta_x$ and $\Delta_y$ (\Cref{fig:squish-pattern}), later extended with adaptive multi-layer formulations for hotspot analysis~\cite{yang2019adaptive}.
Scan lines aligned with polygon edges partition the bounding box into rectangular cells marked $1$ if occupied and $0$ otherwise, while $\Delta_x$ and $\Delta_y$ record the physical distances between consecutive vertical and horizontal scan lines to reconstruct the layout exactly.

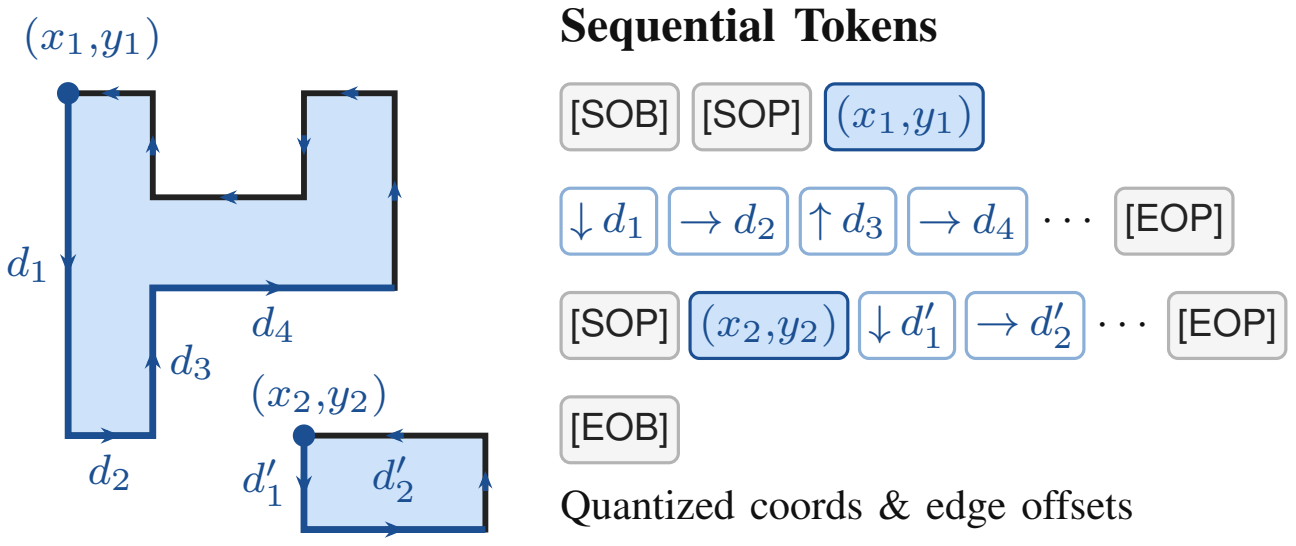
\begin{figure}[t]
    \centering
    \input{figs/sequential_pattern}
    \caption{Sequential polygon representation with quantized coordinates and edge offsets.}
    \label{fig:sequential-pattern}
\end{figure}

\minisection{Sequential layout representations}
To interface with autoregressive sequence models, prior work serializes 2D polygons into 1D token sequences (\Cref{fig:sequential-pattern}).
Examples include ordering polygons by upper-left corners with counterclockwise directional steps and quantized offsets~\cite{wen2022layoutransformer}, serializing multi-layer polygon coordinates as structured text for LLM-based layout repair~\cite{ho2026scale}, encoding Manhattan geometry for layout language models~\cite{chen2024llmhd,li2025llmsraf}, and pairing polygon strings with geometric interval bounds~\cite{chen2025rdfa}.

Neither representation directly fits rule-targeted test synthesis.
Fixed interval vectors $\Delta_x,\Delta_y$ and quantized coordinate tokens describe single physical instances rather than symbolic, rule-constrained layout families.
Moreover, 2D binary matrices are cumbersome for LLMs to construct and lack native cross-layer, diagonal, and area semantics, whereas coordinate-level sequences expose LLMs to numerical precision errors on fine grids.
These gaps motivate SSP in \Cref{sec:ssp}, which combines LLM-friendly 1D serialization with coordinate-free, multi-layer symbolic constraints.

\subsection{Geometric Legalization and Discrete GDS Grid}
\label{subsec:discrete-gds}

Recovering valid physical dimensions from a candidate layout topology requires geometric legalization.
Neural legalizers such as LegalGAN~\cite{zhang2020layout} generally lack formal guarantees for exact, rule-specific constraint satisfaction, whereas analytical Squish-pattern legalizers solve for interval vectors $\Delta_x,\Delta_y$ via track-wise linear inequalities~\cite{yang2019deepattern} or continuous nonlinear programming (NLP) over real variables $\delta_{x_i},\delta_{y_j}\in\mathbb{R}_{>0}$ for single-layer width, spacing, and bilinear area constraints~\cite{wang2023diffpattern,wang2025diffpatternflex}.

This continuous paradigm has two key limitations for rule-targeted qualification.
First, constraints are hardcoded for a fixed subset of basic single-layer rules rather than compiled automatically from heterogeneous DRM text.
Second, physical GDS vertices must lie on the discrete manufacturing grid $x,y\in u\mathbb{Z}$, where $u$ denotes the DBU.
Exporting a continuous NLP solution to GDS therefore requires post-hoc nearest-grid rounding, which can shift an axis-aligned width or spacing by up to $u$ (and perturb diagonal distances or polygon areas accordingly), crossing a rule threshold and flipping an intended \textsc{pass} layout into a \textsc{violation}, or vice versa.
Because qualification requires layouts immediately adjacent to both sides of the rule boundary, and inspired by discrete-grid symbolic compaction and satisfiability modulo theories (SMT)-based cell synthesis~\cite{lee1987vlsi,lee2021spr,cho2024standard}, we formulate physical realization directly as exact integer CP-SAT optimization on the DBU grid (\Cref{sec:exact-construction}).

\subsection{Problem Formulation}
\label{subsec:problem}

Given a target natural-language design rule $r$ from a DRM, our task is to synthesize a finite labeled GDS pattern library $\mathcal{L}_r=\{(L_i,y_i)\}$ covering both polarities $y_i\in\{\textsc{pass},\textsc{violation}\}$, where each $L_i$ lies on the discrete DBU grid and $y_i$ is its intended label with respect to rule $r$.
Let $y_i^{\mathrm{gt}}\in\{\textsc{pass},\textsc{violation}\}$ denote the ground-truth label of $L_i$ evaluated against rule $r$ by a signoff DRC deck.

\begin{mydefinition}[Target-label fidelity and strict rule pass]
For a non-empty library $\mathcal{L}_r$, the \emph{target-label fidelity} $F_r$ is the fraction of layouts matching their ground-truth labels:
\begin{equation}
    F_r = \frac{1}{|\mathcal{L}_r|} \sum_{(L_i,y_i)\in\mathcal{L}_r} \mathbf{1}\!\left[y_i=y_i^{\mathrm{gt}}\right],
    \label{eq:label-fidelity}
\end{equation}
where $\mathbf{1}[\cdot]$ is the indicator function.
To rule out degenerate generators that emit only trivial empty or unrelated \textsc{pass} layouts, the strict \emph{rule-level pass} indicator $V_r\in\{0,1\}$ equals $1$ iff $\mathcal{L}_r$ exports both intended polarities, produces zero geometrically invalid streams, and achieves $F_r=1$.
\end{mydefinition}

\begin{myproblem}[Rule-targeted test pattern synthesis]
Given a natural-language design rule $r$ and a prescribed generation budget, synthesize a paired \textsc{pass}/\textsc{violation} GDS library $\mathcal{L}_r$ that maximizes target-label fidelity $F_r$ (achieving strict rule-level pass $V_r=1$ at $F_r=1$).
Subject to label correctness, the verified-correct layouts ($y_i=y_i^{\mathrm{gt}}$) should jointly optimize two qualification criteria:
(i)~\emph{pattern diversity}, covering distinct geometric topologies and varied physical dimensions per topology; and
(ii)~\emph{boundary proximity}, placing target measurements on both polarities as close to the rule threshold as the discrete DBU grid permits to expose errors in comparison direction, inequality strictness, and grid rounding.
\end{myproblem}

%% file: figs/squish_pattern.tex
\begingroup%
\definecolor{sspDark}{RGB}{34,34,34}%
\definecolor{sspBlue}{RGB}{206,227,250}%
\definecolor{sspKeyBlue}{HTML}{1B4F91}%
\newcommand{\sspMatOne}{\textcolor{sspKeyBlue}{\mathbf{1}}}%
\newcommand{\sspMatZero}{\textcolor{black!65}{0}}%
\begin{tikzpicture}[x=1cm,y=1cm,font=\normalfont\small,
    scan/.style={draw=black!28,line width=.55pt},
    tick/.style={draw=sspDark,line width=.7pt},
    measure/.style={{Stealth[length=2.2pt,width=1.9pt]}-{Stealth[length=2.2pt,width=1.9pt]},
      draw=sspDark,line width=.95pt,shorten <=.45pt,shorten >=.45pt}]
\path[use as bounding box] (-.78,-.06) rectangle (6.96,3.48);
\begin{scope}[y=1.11cm]
\fill[sspBlue]
 (0,.56)--(.56,.56)--(.56,1.44)--(2.16,1.44)--(2.16,2.60)
 --(1.56,2.60)--(1.56,1.98)--(.56,1.98)--(.56,2.60)--(0,2.60)--cycle;
\fill[sspBlue] (1.56,0) rectangle (2.76,.56);
\foreach \xx in {0,.56,1.56,2.16,2.76}
 \draw[scan] (\xx,-.04)--(\xx,2.78);
\foreach \yy in {0,.56,1.44,1.98,2.60}
 \draw[scan] (-.24,\yy)--(2.84,\yy);
\draw[draw=sspDark,line width=1.1pt]
 (0,.56)--(.56,.56)--(.56,1.44)--(2.16,1.44)--(2.16,2.60)
 --(1.56,2.60)--(1.56,1.98)--(.56,1.98)--(.56,2.60)--(0,2.60)--cycle;
\draw[draw=sspDark,line width=1.1pt] (1.56,0) rectangle (2.76,.56);
\foreach \xx in {0,.56,1.56,2.16,2.76}
 \draw[tick] (\xx,2.70)--(\xx,2.82);
\foreach \yy in {0,.56,1.44,1.98,2.60}
 \draw[tick] (-.29,\yy)--(-.15,\yy);
\foreach \left/\right/\ii in {0/.56/1,.56/1.56/2,1.56/2.16/3,2.16/2.76/4}
 \draw[measure] (\left,2.76)--node[above,font=\footnotesize,text=sspDark,inner sep=1.8pt] {$\delta_{x_{\ii}}$} (\right,2.76);
\foreach \bottom/\top/\ii in {1.98/2.60/1,1.44/1.98/2,.56/1.44/3,0/.56/4}
 \draw[measure] (-.22,\bottom)--node[left,font=\footnotesize,text=sspDark,inner sep=2.0pt] {$\delta_{y_{\ii}}$} (-.22,\top);
\end{scope}
\node[anchor=south west,inner sep=0pt,text=sspDark] at (3.42,-.01) {%
\begin{tabular}{@{}l@{}}
\textbf{Topology}\\[1.5pt]
{\renewcommand{\arraystretch}{0.95}$\begin{bmatrix}
 \sspMatOne&\sspMatZero&\sspMatOne&\sspMatZero\\
 \sspMatOne&\sspMatOne&\sspMatOne&\sspMatZero\\
 \sspMatOne&\sspMatZero&\sspMatZero&\sspMatZero\\
 \sspMatZero&\sspMatZero&\sspMatOne&\sspMatOne
\end{bmatrix}$}\\[4pt]
\textbf{Geometry}\\[1.5pt]
$\Delta_x=[\delta_{x_1},\delta_{x_2},\delta_{x_3},\delta_{x_4}]$\\[1.5pt]
$\Delta_y=[\delta_{y_1},\delta_{y_2},\delta_{y_3},\delta_{y_4}]$
\end{tabular}};
\end{tikzpicture}%
\endgroup

%% file: figs/sequential_pattern.tex
\begingroup%
\definecolor{sspDark}{RGB}{34,34,34}%
\definecolor{sspText}{HTML}{111111}%
\definecolor{sspBlue}{RGB}{206,227,250}%
\definecolor{sspKeyBlue}{HTML}{1B4F91}%
\definecolor{seqTagFill}{HTML}{F5F5F5}%
\definecolor{seqTagBorder}{RGB}{180,180,180}%
\definecolor{seqValBorder}{HTML}{8BAFD6}%
\begin{tikzpicture}[x=1cm,y=1cm,font=\normalfont\small,
    polyFill/.style={fill=sspBlue,draw=sspDark,line width=1.1pt},
    walkEdge/.style={draw=sspKeyBlue,line width=1.28pt},
    dirArrow/.style={draw=sspKeyBlue,-{Stealth[length=3.8pt,width=3.0pt]},line width=1.15pt},
    dirArrowSm/.style={draw=sspKeyBlue,-{Stealth[length=3.3pt,width=2.6pt]},line width=1.05pt},
    tok/.style={anchor=west,rounded corners=1.8pt,inner xsep=1.7pt,inner ysep=1.5pt,
      minimum height=12.4pt,line width=.6pt},
    tokCtrl/.style={tok,fill=seqTagFill,draw=seqTagBorder,text=sspDark,font=\scriptsize\sffamily},
    tokData/.style={tok,fill=white,draw=seqValBorder,text=sspKeyBlue,font=\footnotesize},
    tokHi/.style={tok,fill=sspBlue,draw=sspKeyBlue,text=sspKeyBlue,font=\footnotesize}]
\path[use as bounding box] (-.55,-.06) rectangle (8.16,3.48);

\begin{scope}[y=1.11cm]
\draw[polyFill]
 (0,.56)--(.56,.56)--(.56,1.44)--(2.16,1.44)--(2.16,2.60)
 --(1.56,2.60)--(1.56,1.98)--(.56,1.98)--(.56,2.60)--(0,2.60)--cycle;
\draw[polyFill] (1.56,0) rectangle (2.76,.56);

\draw[walkEdge] (0,2.60)--(0,.56)--(.56,.56)--(.56,1.44)--(2.16,1.44);
\draw[dirArrow] (0,1.66)--(0,1.52);
\draw[dirArrow] (.22,.56)--(.35,.56);
\draw[dirArrow] (.56,.94)--(.56,1.08);
\draw[dirArrow] (1.30,1.44)--(1.44,1.44);
\draw[dirArrowSm] (2.16,1.96)--(2.16,2.08);
\draw[dirArrowSm] (1.92,2.60)--(1.80,2.60);
\draw[dirArrowSm] (1.56,2.35)--(1.56,2.23);
\draw[dirArrowSm] (1.12,1.98)--(1.00,1.98);
\draw[dirArrowSm] (.56,2.23)--(.56,2.35);
\draw[dirArrowSm] (.34,2.60)--(.22,2.60);

\fill[sspKeyBlue] (0,2.60) circle[radius=2.1pt];
\node[anchor=south,font=\footnotesize,text=sspKeyBlue,inner sep=1.8pt] at (.16,2.74) {$(x_1\mathord{,}y_1)$};
\node[anchor=east,font=\footnotesize,text=sspKeyBlue,inner sep=1.8pt] at (-.04,1.58) {$d_1$};
\node[anchor=north,font=\footnotesize,text=sspKeyBlue,inner sep=1.8pt] at (.28,.51) {$d_2$};
\node[anchor=west,font=\footnotesize,text=sspKeyBlue,inner sep=1.8pt] at (.60,1.00) {$d_3$};
\node[anchor=north,font=\footnotesize,text=sspKeyBlue,inner sep=1.8pt] at (1.36,1.39) {$d_4$};

\draw[walkEdge] (1.56,.56)--(1.56,0)--(2.76,0);
\draw[dirArrow] (1.56,.33)--(1.56,.20);
\draw[dirArrow] (2.10,0)--(2.23,0);
\draw[dirArrowSm] (2.76,.23)--(2.76,.35);
\draw[dirArrowSm] (2.22,.56)--(2.10,.56);

\fill[sspKeyBlue] (1.56,.56) circle[radius=2.1pt];
\node[anchor=south,font=\footnotesize,text=sspKeyBlue,inner sep=1.8pt] at (1.66,.61) {$(x_2\mathord{,}y_2)$};
\node[anchor=east,font=\footnotesize,text=sspKeyBlue,inner sep=1.8pt] at (1.52,.28) {$d'_1$};
\node[anchor=center,font=\footnotesize,text=sspKeyBlue,inner sep=0pt] at (2.16,.30) {$d'_2$};
\end{scope}

\node[anchor=north west,font=\small\bfseries,text=sspText,inner sep=0pt] at (3.25,3.46) {Sequential Tokens};

\begin{scope}[shift={(3.25,2.73)}]
  \node[tokCtrl] (r1a) at (0,0) {[SOB]};
  \node[tokCtrl,anchor=west] (r1b) at ([xshift=2.2pt]r1a.east) {[SOP]};
  \node[tokHi,anchor=west] (r1c) at ([xshift=2.2pt]r1b.east) {$(x_1\mathord{,}y_1)$};
\end{scope}

\begin{scope}[shift={(3.25,2.04)}]
  \node[tokData] (r2a) at (0,0) {$\downarrow\mkern-1.2mu d_1$};
  \node[tokData,anchor=west] (r2b) at ([xshift=1.8pt]r2a.east) {$\rightarrow\mkern-1.2mu d_2$};
  \node[tokData,anchor=west] (r2c) at ([xshift=1.8pt]r2b.east) {$\uparrow\mkern-1.2mu d_3$};
  \node[tokData,anchor=west] (r2d) at ([xshift=1.8pt]r2c.east) {$\rightarrow\mkern-1.2mu d_4$};
  \node[anchor=west,font=\footnotesize,text=sspText,inner xsep=1.2pt] (r2e) at ([xshift=1.0pt]r2d.east) {$\cdots$};
  \node[tokCtrl,anchor=west] (r2f) at ([xshift=1.0pt]r2e.east) {[EOP]};
\end{scope}

\begin{scope}[shift={(3.25,1.35)}]
  \node[tokCtrl] (r3a) at (0,0) {[SOP]};
  \node[tokHi,anchor=west] (r3b) at ([xshift=1.6pt]r3a.east) {$(x_2\mathord{,}y_2)$};
  \node[tokData,anchor=west] (r3c) at ([xshift=1.6pt]r3b.east) {$\downarrow\mkern-1.4mu d'_1$};
  \node[tokData,anchor=west] (r3d) at ([xshift=1.6pt]r3c.east) {$\rightarrow\mkern-1.4mu d'_2$};
  \node[anchor=west,font=\footnotesize,text=sspText,inner xsep=1.0pt] (r3e) at ([xshift=.8pt]r3d.east) {$\cdots$};
  \node[tokCtrl,anchor=west] (r3f) at ([xshift=.8pt]r3e.east) {[EOP]};
\end{scope}

\begin{scope}[shift={(3.25,0.66)}]
  \node[tokCtrl] (r4a) at (0,0) {[EOB]};
\end{scope}

\node[anchor=south west,font=\footnotesize,text=sspText,inner sep=0pt] at (3.25,0) {Quantized coords \& edge offsets};
\end{tikzpicture}%
\endgroup

%% file: doc/3_method.tex
\section{Methodology}
\label{sec:method}

\begin{figure}[t]
    \centering
    \includegraphics[width=\columnwidth]{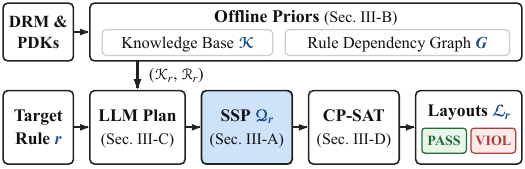}
    \caption{Overview of the \tool{ScalePattern} workflow, linking offline prior construction with online SSP planning and exact CP-SAT layout realization.}
    \label{fig:pipeline}
\end{figure}

\Cref{fig:pipeline} illustrates the overall workflow of \tool{ScalePattern}.
At the core of the framework is SSP (\Cref{sec:ssp}), a coordinate-free intermediate representation that encodes cross-layer topologies and symbolic geometric constraints for label-conditioned layout families.
Building on SSP, \tool{ScalePattern} operates in two stages.
In the offline preparation stage (\Cref{sec:knowledge}), we construct two reusable priors: a structured DRM knowledge base $\mathcal{K}$ and a rule dependency graph $G$.
In the online synthesis stage, given a target rule $r$, an LLM-based planner retrieves rule-specific context from $(\mathcal{K}, G)$ to synthesize and iteratively expand a diverse candidate set $\mathcal{Q}_r$ of SSPs (\Cref{sec:planning}).
Finally, an exact integer CP-SAT backend compiles each candidate $Q \in \mathcal{Q}_r$ onto the discrete GDS grid, driving target measurements to rule boundaries and generating geometrically diverse layouts in $\mathcal{L}_r$ (\Cref{sec:exact-construction}).

\subsection{Symbolic Squish Pattern}
\label{sec:ssp}

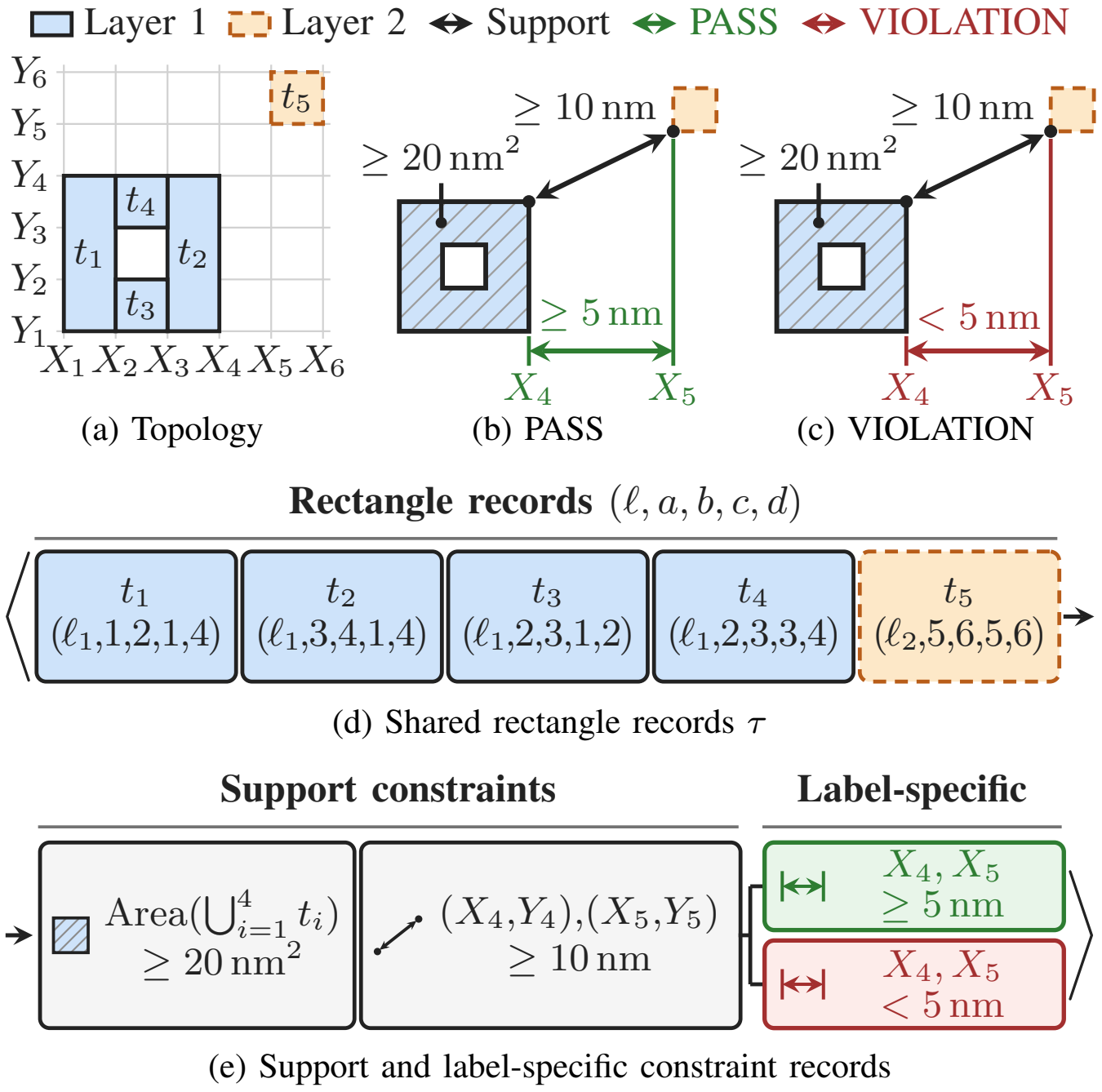
\begin{figure}[t]
    \centering
    \input{figs/ssp_mechanism}
    \caption{Geometric semantics and serialized representation of an SSP.}
    \label{fig:ssp-mechanism}
\end{figure}

Building on the topology--geometry separation of classical Squish Pattern (\Cref{subsec:squish-pattern}), SSP replaces the single-layer binary matrix and fixed interval vectors with layer-tagged symbolic rectangles and relational geometric constraints, enabling compact specification of multi-layer layout families (\Cref{fig:ssp-mechanism}).

\minisection{Cross-layer topologies}
We define a unified symbolic Manhattan grid across all layers using ordered coordinate variables $X_1<\cdots<X_m$ and $Y_1<\cdots<Y_n$.
A layout topology is represented by a sequence $\tau$ of rectangle records referencing this shared set of grid lines.
Each rectangle record $t\in\tau$ takes the form
\begin{equation}
    t=(\ell,a,b,c,d),
    \quad 1\le a<b\le m,\;\; 1\le c<d\le n,
    \label{eq:ssp-rectangle}
\end{equation}
which specifies an axis-aligned rectangle $[X_a,X_b]\times[Y_c,Y_d]$ on layer $\ell$.
Shared indices identify aligned boundaries, while their ordering determines relative placement.
On the same layer, abutting or overlapping rectangles form complex rectilinear polygons (e.g., L-shapes, notches, or rings with holes) through their union.
Across different layers, because all rectangles share the same grid lines, cross-layer edge alignment and planar overlap are captured directly by referencing common coordinate indices.
For example, in \Cref{fig:ssp-topology}, rectangles $t_1$--$t_4$ on layer $\ell_1$ abut along shared grid lines to form a closed ring with an internal hole, while $t_5$ on layer $\ell_2$ is placed relative to the same grid lines.
Thus, $\tau$ allows an LLM to construct multi-layer Manhattan topologies symbolically without enumerating dense cell matrices or assigning physical coordinates.

\minisection{Symbolic geometric constraints}
SSP expresses geometric requirements through three measurement types: axis-aligned line distance, diagonal point-to-point distance, and orthogonal-region area, as illustrated in \Cref{fig:ssp-pass,fig:ssp-violation}.

Let $\mathbf{z}=(\mathbf{X},\mathbf{Y})$ denote a physical coordinate assignment to the grid lines that preserves their strict ordering.
Each symbolic constraint $g$ takes the form
\begin{equation}
    g(\mathbf{z}):\quad
    m_g(\mathbf{z})\;\circ_g\;\theta_g,
    \label{eq:ssp-relation}
\end{equation}
where $m_g(\mathbf{z})$ is a geometric measurement on the grid, $\theta_g$ is its physical threshold, and $\circ_g\in\{<,\leq,>,\geq,=,\neq\}$.
First, the axis-aligned distance between two parallel coordinate lines,
\begin{equation}
    m_{\mathrm{line}}(\mathbf{z})=
    |X_b-X_a|\quad\text{or}\quad|Y_d-Y_c|,
    \label{eq:line-distance}
\end{equation}
captures both primary rule checks (e.g., width, spacing, enclosure, and extension) and auxiliary applicability conditions such as edge length or parallel run length (PRL).
Second, the Euclidean distance between two grid vertices $(X_a,Y_c)$ and $(X_b,Y_d)$,
\begin{equation}
    m_{\mathrm{point}}(\mathbf{z})=
    \sqrt{(X_b-X_a)^2+(Y_d-Y_c)^2},
    \quad a\ne b,\;\; c\ne d,
    \label{eq:point-distance}
\end{equation}
captures diagonal corner-to-corner spacing.
Third, the area of an orthogonal region $\Omega$,
\begin{equation}
    m_{\mathrm{area}}(\mathbf{z})=\operatorname{area}(\Omega;\mathbf{z}),
    \label{eq:area-relation}
\end{equation}
is defined over a closed outer vertex loop and optional disjoint inner hole loops whose areas are subtracted.
Because all loop vertices lie on the shared grid intersections $(X_i,Y_j)$, $\Omega$ can measure either a multi-rectangle material polygon (e.g., the ring $\bigcup_{i=1}^{4}t_i$ in \Cref{fig:ssp-pass}) or an enclosed void cavity.
Referencing the same coordinate indices binds all three measurement types directly to the rectangle topology $\tau$.

\minisection{Label-conditioned layout families}
Test layouts of opposite polarities often share the same topology and applicability preconditions, differing only in the target check.
SSP captures this shared structure once and pairs it with polarity-specific conditions:
\begin{equation}
    Q=\left(\tau,\mathcal{C}^{\mathrm{sup}},
    \{\mathcal{C}^{y}\}\right),
    \label{eq:ssp}
\end{equation}
where $\mathcal{C}^{\mathrm{sup}}$ encodes the shared geometric context (e.g., rule trigger conditions and auxiliary feature dimensions), and $\mathcal{C}^{y}$ specifies the target constraints for each supported label $y\in\{\textsc{pass},\textsc{violation}\}$.
When both polarities can be realized on $\tau$, a single SSP includes both $\mathcal{C}^{\textsc{pass}}$ and $\mathcal{C}^{\textsc{violation}}$ (\Cref{fig:ssp-pass,fig:ssp-violation}); when a rule involves polarity-specific topologies (e.g., exemption scenarios) or multiple disjunctive violation modes, an SSP may specify only the relevant label $y$.
For each supported label $y$, the order-preserving coordinate assignments $\mathbf{z}$ that jointly satisfy all constraints in $\mathcal{C}^{\mathrm{sup}}\cup\mathcal{C}^{y}$ define the corresponding layout family.

Moreover, because both rectangle tuples (\Cref{eq:ssp-rectangle}) and geometric constraint predicates (\Cref{eq:ssp-relation,eq:line-distance,eq:point-distance,eq:area-relation}) reference the same symbolic grid indices, an entire multi-layer SSP can be directly linearized into a compact 1D sequence of structured records, as illustrated in \Cref{fig:ssp-pass-sequence,fig:ssp-violation-sequence}.
Unlike the 2D cell-by-cell occupancy matrix of classical Squish Pattern, where inserting or aligning features requires globally resizing and editing matrix rows and columns, this sequential record format allows an autoregressive LLM to construct and modify complex topologies simply by emitting symbolic tuples.
Furthermore, mapping $\tau$ and its constraints directly onto a compact symbolic grid diagram lets engineers visually audit cross-layer alignments and target versus support constraints before inspecting realized GDS instances.

\subsection{Offline Prior Construction}
\label{sec:knowledge}

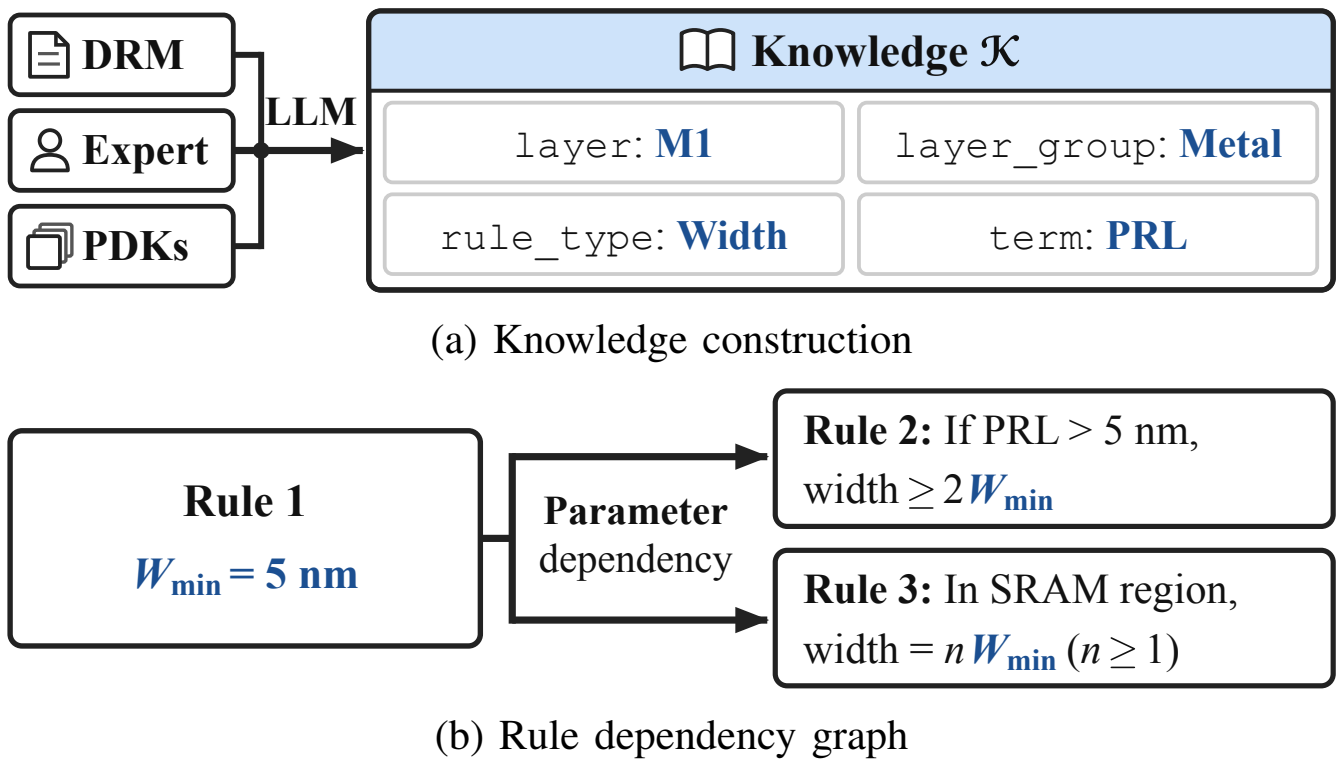
\begin{figure}[t]
    \centering
    \input{figs/knowledge_ssp_panels}
    \caption{Offline priors constructed for SSP planning: (a) structured knowledge base $\mathcal{K}$ and (b) rule dependency graph $G$.}
    \label{fig:knowledge-generation}
\end{figure}

Accurately translating natural-language design rules into SSPs requires technology-specific terminology and cross-rule dependencies.
To provide this foundation, \tool{ScalePattern} constructs two reusable offline priors (\Cref{fig:knowledge-generation}): a structured domain knowledge base $\mathcal{K}$ and a directed rule dependency graph $G$.

\minisection{Structured knowledge base construction}
Interpreting a design rule relies on domain concepts scattered across the DRM as well as general EDA conventions, where generic retrieval often struggles with specialized terminology~\cite{pu2025rageda}.
As illustrated in \Cref{fig:knowledge-construction}, LLM agents construct a unified knowledge base $\mathcal{K}$ from DRM tables and text, public PDK documentation, and domain expert annotations.
Entries are indexed by category (\texttt{layer}, \texttt{layer\_group}, \texttt{rule\_type}, and \texttt{term}) and canonical key, storing each structured definition alongside its source provenance.
Specifically, \texttt{layer} records physical GDS layer mappings or boolean derivation formulas for derived layers; \texttt{layer\_group} lists member layers referenced collectively; \texttt{rule\_type} defines normalized check categories; and \texttt{term} specifies domain terminology and geometric measurement conventions.
Consolidation agents merge these sources into $\mathcal{K}$ for direct retrieval during planning.

To support continuous quality supervision rather than static one-time extraction, \tool{ScalePattern} traces target-label mismatches on evaluated rules back to the knowledge entries retrieved during planning.
Entries exhibiting high empirical mismatch rates across their referencing rules are prioritized via their recorded provenance for expert or LLM-assisted refinement across synthesis cycles.

\minisection{Automatic rule dependency graph construction}
Design rules in a DRM rarely stand in isolation; interpreting a rule often requires parameters, structural definitions, or conversion constants specified in other rules, as illustrated in \Cref{fig:rule-references}.
To capture these cross-rule dependencies, an LLM analyzes the rule catalog $\mathcal{R}$ and the knowledge base $\mathcal{K}$ to construct a directed rule dependency graph $G=(\mathcal{R},\mathcal{E})$:
\begin{equation}
    \mathcal{E}=\{(r',r):r\text{ depends on information defined in }r'\},
    \label{eq:rule-reference}
\end{equation}
where each directed edge $r'\rightarrow r$ points from the information source $r'$ to the dependent rule $r$.
We model three types of dependencies:
(1) \emph{parameter dependencies}, where $r$ references a baseline threshold or formula operand defined in $r'$ (e.g., multiples of minimum width $W_{\min}$ in \Cref{fig:rule-references});
(2) \emph{object-definition dependencies}, where $r$ refers to a layout construct whose structural or placement definition is specified in $r'$; and
(3) \emph{geometric-conversion dependencies}, where $r$ uses a dimension from $r'$ to convert indirect specifications (such as track counts or center-to-center pitch) into edge-to-edge distances.

\subsection{Context-Grounded SSP Planning and Topology Expansion}
\label{sec:planning}

\begin{figure}[t]
    \centering
    \includegraphics[width=\columnwidth]{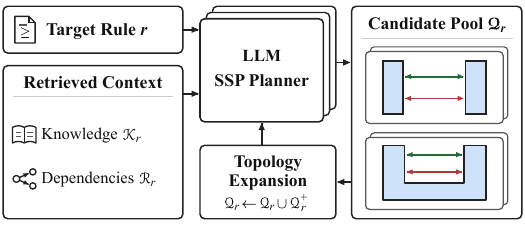}
    \caption{Online context-grounded SSP planning and iterative topology expansion for a target rule $r$.}
    \label{fig:ssp-planners}
\end{figure}

Given a target rule $r$, the online stage retrieves relevant context from $\mathcal{K}$ and $G$, synthesizes initial SSP candidates, and expands their topological diversity iteratively (\Cref{fig:ssp-planners}).

\minisection{Rule-specific context retrieval}
To supply focused context for rule $r$, \tool{ScalePattern} extracts two subsets from the offline priors.
First, a retrieval agent inspects rule $r$ against the index of $\mathcal{K}$ and collects the relevant knowledge entries $\mathcal{K}_r \subseteq \mathcal{K}$ covering its layers, rule type, and domain terms.
Second, we query the dependency graph $G=(\mathcal{R},\mathcal{E})$ for the direct one-hop predecessors $\mathcal{R}_r = \{r'\in\mathcal{R} : (r',r)\in\mathcal{E}\}$.
Restricting graph retrieval to one-hop predecessors supplies the required parameters, object definitions, or conversion constants without imposing the referenced rules' independent checks on the test pattern.

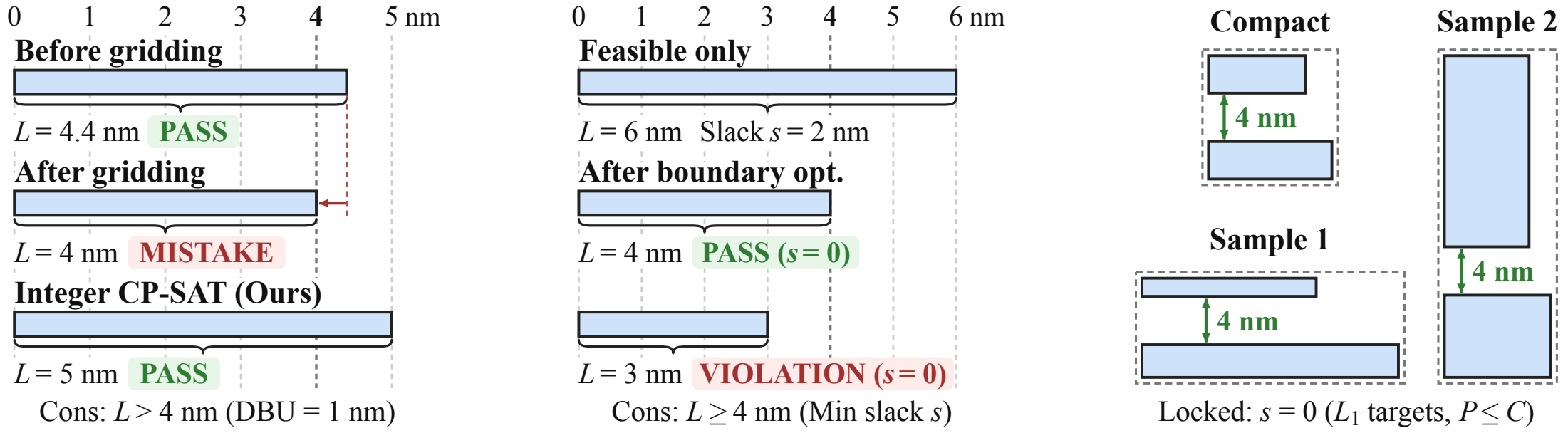
\begin{figure*}[t]
    \centering
    \input{figs/construction_panels}
    \caption{Exact boundary-first CP-SAT pattern construction on the discrete DBU grid.}
    \label{fig:construction-pipeline}
\end{figure*}

\minisection{Knowledge-grounded SSP planning}
Conditioned on the target rule $r$, retrieved knowledge $\mathcal{K}_r$, referenced rules $\mathcal{R}_r$, and the SSP schema, the LLM planner synthesizes an initial candidate set $\mathcal{Q}_r$ directly from scratch.
For each candidate $Q=(\tau,\mathcal{C}^{\mathrm{sup}},\{\mathcal{C}^{y}\})\in\mathcal{Q}_r$, the planner constructs a multi-layer rectangle topology $\tau$ over concrete layers defined in $\mathcal{K}_r$, encodes applicability preconditions into the shared support set $\mathcal{C}^{\mathrm{sup}}$, and encodes the target check (or its negation) into $\mathcal{C}^{\textsc{pass}}$ and $\mathcal{C}^{\textsc{violation}}$ (\Cref{eq:ssp-relation}).
During constraint authoring, cross-rule parameters or geometric conversions from $\mathcal{R}_r$ are resolved into concrete physical thresholds $\theta_g$.
Each candidate $Q\in\mathcal{Q}_r$ follows \Cref{eq:ssp} and supports one or both labels, while $\mathcal{Q}_r$ collectively covers both $y\in\{\textsc{pass},\textsc{violation}\}$.

\minisection{Recursive topology expansion}
A single planning pass often converges on only one or two common layout configurations, whereas thorough rule qualification requires diverse geometric arrangements.
To broaden topological coverage, we deduplicate $\mathcal{Q}_r$ by comparing the layer-wise polygon arrangements induced by $\tau$ (ignoring redundant rectangle subdivisions and symmetric rotations or reflections).
Whenever the number of distinct topologies in $\mathcal{Q}_r$ falls below a target threshold, we re-query the LLM planner conditioned on $(r, \mathcal{K}_r, \mathcal{R}_r, \mathcal{Q}_r)$ to synthesize additional distinct candidates $\mathcal{Q}_r^+$ and merge $\mathcal{Q}_r \leftarrow \mathcal{Q}_r \cup \mathcal{Q}_r^+$.
We deduplicate the pool after each round until either the target count (3 in our experiments) or the expansion-round cap (3 rounds) is reached.
The consolidated candidate set $\mathcal{Q}_r$ is then passed to \Cref{sec:exact-construction} for physical realization on the discrete GDS grid.

\subsection{Exact Boundary-First Pattern Construction}
\label{sec:exact-construction}

As illustrated in \Cref{fig:construction-pipeline}, given an SSP candidate $Q\in\mathcal{Q}_r$ and a supported label $y\in\{\textsc{pass},\textsc{violation}\}$, \tool{ScalePattern} determines physical coordinates on the discrete GDS grid via exact CP-SAT optimization combining integer DBU compilation (\Cref{fig:construction-formulation}), boundary-first slack minimization (\Cref{fig:construction-boundary}), and geometric diversification (\Cref{fig:construction-diversification}).

\minisection{Integer CP-SAT formulation}
To avoid quantization errors from rounding continuous solutions (\Cref{subsec:discrete-gds}), and inspired by exact grid-constrained compaction and SMT layout synthesis~\cite{lee1987vlsi,lee2021spr,cho2024standard}, we solve for grid coordinates directly in integer DBUs.
Let $\hat{\mathbf{z}}=(\hat{\mathbf{X}},\hat{\mathbf{Y}})$ denote the integer coordinate assignment on the DBU grid, corresponding to physical coordinates $X_i=u\hat{X}_i$ and $Y_j=u\hat{Y}_j$ for DBU size $u$.
The full pattern window has prescribed width $uW$ and height $uH$ ($W,H\in\mathbb{Z}_{>0}$ in DBUs), enforced via non-emitted frame boundary anchors $\hat{X}_0=\hat{Y}_0=0$ and $\hat{X}_{m+1}=W,\;\hat{Y}_{n+1}=H$ that provide a well-defined evaluation domain for global-scope rules while leaving pattern coordinates free inside $[0,W]\times[0,H]$.
For each constraint $g\in\mathcal{C}^{\mathrm{sup}}\cup\mathcal{C}^y$, we convert its physical threshold $\theta_g$ into integer DBU units ($\theta_g/u$ for line distances, $\theta_g^2/u^2$ for squared point distances, and $\theta_g/u^2$ for region areas) and compile the operator $\circ_g$ into an exact integer comparison $(\widehat\circ_g,\widehat\theta_g)$ via floor or ceiling rounding according to the inequality direction.
The SSP candidate $Q$ under target label $y$ becomes the following integer constraint system, with each geometric row applied to its corresponding measurement type:
\begin{equation}
\left\{
\begin{alignedat}{2}
 &\hat{X}_0=\hat{Y}_0=0,\; \hat{X}_{m+1}=W,\; \hat{Y}_{n+1}=H,
 &\;&\text{\footnotesize anchors},\\
 &0\le\hat{X}_1<\cdots<\hat{X}_m\le W,\; \hat{X}_i\in\mathbb{Z},
 &&\text{\footnotesize $x$-grid},\\
 &0\le\hat{Y}_1<\cdots<\hat{Y}_n\le H,\; \hat{Y}_j\in\mathbb{Z},
 &&\text{\footnotesize $y$-grid},\\
 &|\hat{X}_b-\hat{X}_a|\ \text{or}\ |\hat{Y}_d-\hat{Y}_c|
       \;\widehat\circ_g\;\widehat\theta_g,
 &&\text{\footnotesize line, \Cref{eq:line-distance}},\\
 &(\hat{X}_b-\hat{X}_a)^2+(\hat{Y}_d-\hat{Y}_c)^2
       \;\widehat\circ_g\;\widehat\theta_g,
 &&\text{\footnotesize point, \Cref{eq:point-distance}},\\
 &\sum_{(i,j)\in\mathcal{I}_g}
   (\hat{X}_{i+1}-\hat{X}_i)(\hat{Y}_{j+1}-\hat{Y}_j)
       \;\widehat\circ_g\;\widehat\theta_g,
 &&\text{\footnotesize area, \Cref{eq:area-relation}}.
\end{alignedat}
\right.
\label{eq:integer-constraint-system}
\end{equation}
Here, $\mathcal{I}_g$ indexes the grid cells inside the orthogonal region $\Omega$ of area constraint $g$, excluding holes.
Products and squared coordinate differences are encoded using exact integer multiplication constraints in CP-SAT~\cite{ortools}.
The resulting feasible set $\mathcal{F}$ contains all integer coordinate assignments $\hat{\mathbf{z}}$ satisfying \Cref{eq:integer-constraint-system} directly on the GDS grid.

\minisection{Boundary-first slack minimization}
To generate critical test patterns rather than trivial layouts far from the rule threshold (\Cref{subsec:problem}), we drive target measurements as close as possible to the rule boundary while satisfying all constraints in the feasible set $\mathcal{F}$.

While shared support constraints in $\mathcal{C}^{\mathrm{sup}}$ are enforced as hard feasibility conditions, we define a non-negative boundary slack $s_g\ge 0$ for each label-specific target constraint $g\in\mathcal{C}^y$ as the absolute difference between its integer measurement in \Cref{eq:integer-constraint-system} and the nearest admissible integer boundary specified by $(\widehat\circ_g,\widehat\theta_g)$.
For example, an integer measurement constrained to be strictly less than $4$ has its nearest admissible boundary at $3$, where the slack is $s_g=0$.
To tighten all target measurements simultaneously, we formulate a lexicographic minimization over the feasible set $\mathcal{F}$:
\begin{equation}
 \underset{\hat{\mathbf{z}}\in\mathcal{F}}{\operatorname{lexmin}}
 \left(\max_{g\in\mathcal{C}^y}s_g,
       \sum_{g\in\mathcal{C}^y}s_g\right).
 \label{eq:boundary-objective}
\end{equation}
Here, the CP-SAT solver first minimizes the worst-case boundary slack $\max_{g\in\mathcal{C}^y}s_g$, and subsequently minimizes the total slack $\sum_{g\in\mathcal{C}^y}s_g$ without degrading the worst-case optimum.
All slacks are evaluated in the native integer units of \Cref{eq:integer-constraint-system}, and the resulting optimal maximum and total slacks define the boundary score locked during geometric diversification.

\minisection{Geometric diversification}
To provide physical diversity alongside topological diversity (\Cref{subsec:problem}), we synthesize multiple distinct realizations from each SSP candidate $Q$ while locking the optimal boundary slacks from \Cref{eq:boundary-objective}.
Let $\mathcal{F}^* \subseteq \mathcal{F}$ denote this boundary-optimal feasible subset, and let $\mathbf{d}(\hat{\mathbf{z}})$ be the translation-invariant gap vector consisting of the consecutive positive DBU intervals between grid lines referenced by rectangle edges in $\tau$ along both axes.
Its $L_1$ norm equals the half-perimeter bounding-box footprint of $\tau$, $P(\hat{\mathbf{z}}) = \|\mathbf{d}(\hat{\mathbf{z}})\|_1$.

We first solve for a compact reference layout in $\mathcal{F}^*$ with minimum half-perimeter footprint $P_0 = \min_{\hat{\mathbf{z}} \in \mathcal{F}^*} P(\hat{\mathbf{z}})$, and set an escalating footprint cap $C$ at $1.5\times$, $2.0\times$, and $4.0\times$ of $P_0$ (rounded down to integer DBUs).
For each of the $K$ additional realizations, we sample a footprint budget in $[P_0, C]$, randomly partition it into an integer target gap vector $\tilde{\mathbf{d}}$ (\Cref{fig:construction-diversification}), and project $\tilde{\mathbf{d}}$ onto $\mathcal{F}^*$ via an $L_1$-deviation CP-SAT solve:
\begin{equation}
    \min_{\hat{\mathbf{z}} \in \mathcal{F}^*} \; \bigl\|\mathbf{d}(\hat{\mathbf{z}}) - \tilde{\mathbf{d}}\bigr\|_1
    \quad \text{s.t.} \quad P(\hat{\mathbf{z}}) \le C,
    \label{eq:geometric-objectives}
\end{equation}
subject to excluding previously accepted translation-normalized layouts.
Through this budget-controlled $L_1$ projection, \tool{ScalePattern} scales physical diversity directly with the sampling budget $K$ and exports distinct, grid-aligned GDS layouts $(L_i,y)\in\mathcal{L}_r$ anchored to the discrete rule boundary.

%% file: figs/ssp_mechanism.tex
\begingroup%
\definecolor{sspDark}{RGB}{34,34,34}%
\definecolor{sspBlue}{RGB}{206,227,250}%
\definecolor{sspAmberFill}{HTML}{FDE8C8}%
\definecolor{sspAmberBorder}{HTML}{B85D19}%
\definecolor{sspSupportFill}{HTML}{F5F5F5}%
\definecolor{sspPass}{HTML}{2E7D32}%
\definecolor{sspPassFill}{HTML}{E8F5E9}%
\definecolor{sspViolation}{HTML}{A32F2F}%
\definecolor{sspViolFill}{HTML}{FDECEA}%
\tikzset{%
  sspShape/.style={draw=sspDark,fill=sspBlue,line width=.9pt},%
  sspUpper/.style={draw=sspAmberBorder,fill=sspAmberFill,densely dashed,line width=.9pt},%
  sspPolyOutline/.style={draw=sspDark,line width=1.1pt},%
  sspMeasure/.style={<->,>=stealth,line width=1.15pt}%
}%
\newcommand{\sspPanel}[1]{%
\begin{tikzpicture}[x=1cm,y=1cm,font=\normalfont\small]
\ifnum#1=0
  \path[use as bounding box] (-.49,-.52) rectangle (2.25,2.20);
  \foreach \pos/\ii in {0/1,.42/2,.84/3,1.26/4,1.68/5,2.10/6}{
    \draw[black!18,line width=.42pt] (\pos,-.06)--(\pos,2.16);
    \draw[black!18,line width=.42pt] (-.06,\pos)--(2.16,\pos);
    \node[anchor=north,font=\small,text=sspDark,inner sep=.8pt] at (\pos,-.08) {$X_{\mkern-1mu\ii}$};
    \node[anchor=east,font=\small,text=sspDark,inner sep=.8pt] at (-.08,\pos) {$Y_{\mkern-1mu\ii}$};}
  \draw[sspShape] (0,0) rectangle (.42,1.26);
  \draw[sspShape] (.84,0) rectangle (1.26,1.26);
  \draw[sspShape] (.42,0) rectangle (.84,.42);
  \draw[sspShape] (.42,.84) rectangle (.84,1.26);
  \draw[sspUpper] (1.68,1.68) rectangle (2.10,2.10);
  \node[font=\small,text=sspDark] at (.21,.63) {$t_1$};
  \node[font=\small,text=sspDark] at (1.05,.63) {$t_2$};
  \node[font=\small,text=sspDark] at (.63,.21) {$t_3$};
  \node[font=\small,text=sspDark] at (.63,1.05) {$t_4$};
  \node[font=\small,text=sspDark] at (1.89,1.89) {$t_5$};
\else
  \path[use as bounding box] (-.34,-.52) rectangle (2.59,2.20);
  \ifnum#1=1
    \def\sspRole{sspPass}\def\sspBound{\geq}
  \else
    \def\sspRole{sspViolation}\def\sspBound{<}
  \fi
  \def\sspViaLeft{2.22}
  \def\sspMeasuredArea{(0,0) rectangle (1.05,1.05) (.35,.35) rectangle (.70,.70)}
  \fill[sspBlue,even odd rule] \sspMeasuredArea;
  \begin{scope}[even odd rule]
    \clip \sspMeasuredArea;
    \foreach \sspHatchOffset in {-1.05,-.86,...,1.05}{
      \draw[black!38,line width=.42pt] (\sspHatchOffset,0)--({\sspHatchOffset+1.05},1.05);}
  \end{scope}
  \draw[sspPolyOutline,even odd rule] \sspMeasuredArea;
  \draw[sspUpper] (\sspViaLeft,1.62) rectangle ({\sspViaLeft+.35},1.97);
  \node[anchor=south,font=\small,text=sspDark,inner sep=1pt] at (.34,1.22) {$\geq 20\,\mathrm{nm}^{2}$};
  \draw[sspDark,line width=1.0pt] (.34,1.20)--(.34,.88);
  \fill[sspDark] (.34,.88) circle[radius=1.3pt];
  \draw[sspMeasure,sspDark,shorten <=1.7pt,shorten >=1.7pt] (1.05,1.05)--(\sspViaLeft,1.62);
  \node[anchor=south,font=\small,text=sspDark,inner sep=1pt] at (1.50,1.63) {$\geq 10\,\mathrm{nm}$};
  \draw[\sspRole,line width=.9pt] (1.05,-.28)--(1.05,-.04);
  \draw[\sspRole,line width=.9pt] (\sspViaLeft,-.28)--(\sspViaLeft,1.56);
  \draw[sspMeasure,\sspRole] (1.05,-.16)--(\sspViaLeft,-.16);
  \fill[sspDark] (1.05,1.05) circle[radius=1.5pt];
  \fill[sspDark] (\sspViaLeft,1.62) circle[radius=1.5pt];
  \node[anchor=south,font=\small,text=\sspRole,inner sep=1pt] at ({(1.05+\sspViaLeft)/2},-.04) {$\sspBound 5\,\mathrm{nm}$};
  \node[anchor=north,font=\small,text=\sspRole,inner sep=1pt] at (1.05,-.30) {$X_4$};
  \node[anchor=north,font=\small,text=\sspRole,inner sep=1pt] at (\sspViaLeft,-.30) {$X_5$};
\fi
\end{tikzpicture}}

\newcommand{\sspAreaGlyph}{%
  \begin{tikzpicture}[x=1pt,y=1pt,baseline=(current bounding box.center)]
    \fill[sspBlue] (0,0) rectangle (8.0,8.0);
    \begin{scope}
      \clip (0,0) rectangle (8.0,8.0);
      \foreach \stripe in {-8,-5,...,8.0}{
        \draw[black!45,line width=.4pt] (\stripe,0)--({\stripe+8.0},8.0);}
    \end{scope}
    \draw[sspDark,line width=.7pt] (0,0) rectangle (8.0,8.0);
  \end{tikzpicture}}
\newcommand{\sspPointGlyph}{%
  \begin{tikzpicture}[x=1pt,y=1pt,baseline=(current bounding box.center)]
    \draw[sspDark,{Stealth[length=2.2pt,width=1.9pt]}-{Stealth[length=2.2pt,width=1.9pt]},
      line width=.72pt,shorten <=.6pt,shorten >=.6pt] (0,0)--(9.5,7.5);
    \fill[sspDark] (0,0) circle[radius=.85pt] (9.5,7.5) circle[radius=.85pt];
  \end{tikzpicture}}
\newcommand{\sspGapGlyph}[1]{%
  \begin{tikzpicture}[x=1pt,y=1pt,baseline=(current bounding box.center)]
    \draw[#1,<->,>=stealth,line width=.75pt] (0,0)--(9.5,0);
    \draw[#1,line width=.75pt] (0,-3.5)--(0,3.5) (9.5,-3.5)--(9.5,3.5);
  \end{tikzpicture}}
\newcommand{\sspRectTuple}[5]{(\mkern-1.5mu \ell_{#1}\mkern-1.2mu\mathord{,}\mkern-.7mu #2\mkern-.5mu\mathord{,}\mkern-.5mu #3\mkern-.5mu\mathord{,}\mkern-.5mu #4\mkern-.5mu\mathord{,}\mkern-.5mu #5\mkern-1mu)}

\newcommand{\sspSeqRects}{%
\begin{tikzpicture}[x=1pt,y=1pt,
  sspRecord/.style={anchor=west,align=center,rounded corners=2.2pt,inner sep=1.1pt,
    minimum height=30pt,font=\small,line width=.9pt},
  sspLayerOne/.style={sspRecord,fill=sspBlue,draw=sspDark,text=sspDark,minimum width=46.0pt},
  sspLayerTwo/.style={sspRecord,fill=sspAmberFill,draw=sspAmberBorder,densely dashed,text=sspDark,minimum width=46.0pt}]
  \path[use as bounding box] (0,0) rectangle (252,48.5);
  \node[font=\small\bfseries,text=sspDark,inner sep=0pt] at (125.1,42.5) {Rectangle records $(\ell,a,b,c,d)$};
  \draw[black!55,line width=.7pt] (7.2,34.5)--(243.0,34.5);
  \node[text=sspDark,inner sep=0pt] at (3.2,16.5) {$\Bigg\langle$};
  \foreach \i/\x/\a/\b/\c/\d in {1/7.2/1/2/1/4,2/54.65/3/4/1/4,3/102.1/2/3/1/2,4/149.55/2/3/3/4}{
    \node[sspLayerOne] at (\x,16.5) {$t_{\i}$\\$\sspRectTuple{1}{\a}{\b}{\c}{\d}$};}
  \node[sspLayerTwo] at (197.0,16.5) {$t_5$\\$\sspRectTuple{2}{5}{6}{5}{6}$};
  \draw[sspDark,->,>=stealth,line width=.95pt] (244.4,16.5)--(251.5,16.5);
\end{tikzpicture}}

\newcommand{\sspSeqConstraints}{%
\begin{tikzpicture}[x=1pt,y=1pt,
  sspRecord/.style={anchor=west,align=center,rounded corners=2.2pt,inner sep=1.1pt,
    font=\small,line width=.9pt},
  sspSupport/.style={sspRecord,fill=sspSupportFill,draw=sspDark,text=sspDark,minimum height=42.8pt},
  sspConstraintText/.style={font=\small,align=center,inner sep=0pt},
  sspConstraintIcon/.style={anchor=west,inner sep=0pt}]
  \path[use as bounding box] (0,0) rectangle (252,61.5);
  \node[font=\small\bfseries,text=sspDark,inner sep=0pt] at (88.75,55.5) {Support constraints};
  \node[font=\small\bfseries,text=sspDark,inner sep=0pt] at (209.5,55.5) {Label-specific};
  \draw[black!55,line width=.7pt] (8.0,47.5)--(169.5,47.5) (175.0,47.5)--(244.0,47.5);
  \draw[sspDark,->,>=stealth,line width=.95pt] (.5,22.5)--(6.8,22.5);
  \node[sspSupport,minimum width=72.5pt] (areaRecord) at (8.0,22.5) {};
  \node[sspConstraintIcon] at ([xshift=3.0pt]areaRecord.west) {\sspAreaGlyph};
  \node[sspConstraintText,anchor=west,text=sspDark] at ([xshift=15.0pt]areaRecord.west)
    {$\mathrm{Area}(\bigcup_{i=1}^{4}t_i)$\\[0.8pt]$\geq 20\,\mathrm{nm}^2$};
  \node[sspSupport,minimum width=87.5pt] (pointRecord) at (82.0,22.5) {};
  \node[sspConstraintIcon] at ([xshift=3.2pt]pointRecord.west) {\sspPointGlyph};
  \node[sspConstraintText,anchor=west,text=sspDark] at ([xshift=18.2pt]pointRecord.west)
    {$(X_4\mathord{,}Y_4)\mathord{,}(X_5\mathord{,}Y_5)$\\[0.8pt]$\geq 10\,\mathrm{nm}$};
  \draw[sspDark,line width=.9pt] (169.5,22.5)--(172.2,22.5);
  \draw[sspDark,line width=.9pt] (172.2,11.2)--(172.2,33.8);
  \draw[sspDark,line width=.9pt] (172.2,33.8)--(175.0,33.8);
  \draw[sspDark,line width=.9pt] (172.2,11.2)--(175.0,11.2);
  \node[sspRecord,minimum width=69.0pt,minimum height=20.2pt,line width=1.0pt,draw=sspPass,fill=sspPassFill] (passRecord) at (175.0,33.8) {};
  \node[sspConstraintIcon] at ([xshift=4.0pt]passRecord.west) {\sspGapGlyph{sspPass}};
  \node[sspConstraintText,text=sspPass] at ([xshift=6.5pt]passRecord.center)
    {$X_4,X_5$\\[-0.8pt]$\geq 5\,\mathrm{nm}$};
  \node[sspRecord,minimum width=69.0pt,minimum height=20.2pt,line width=1.0pt,draw=sspViolation,fill=sspViolFill] (violRecord) at (175.0,11.2) {};
  \node[sspConstraintIcon] at ([xshift=4.0pt]violRecord.west) {\sspGapGlyph{sspViolation}};
  \node[sspConstraintText,text=sspViolation] at ([xshift=6.5pt]violRecord.center)
    {$X_4,X_5$\\[-0.8pt]$< 5\,\mathrm{nm}$};
  \node[text=sspDark,inner sep=0pt] at (248.6,22.5) {$\Bigg\rangle$};
\end{tikzpicture}}

\captionsetup[subfloat]{font=footnotesize,justification=centering,farskip=1pt,nearskip=2pt}
\begin{minipage}{\columnwidth}
\centering
\noindent\makebox[\linewidth][c]{\small\color{sspDark}%
\tikz[baseline=0.3pt]\draw[sspShape] (0,0) rectangle (.32,.18);\;Layer 1\enspace
\tikz[baseline=0.3pt]\draw[sspUpper] (0,0) rectangle (.32,.18);\;Layer 2\enspace
\tikz[baseline=-.6ex]\draw[sspMeasure,sspDark] (0,0)--(.36,0);\;Support\enspace
\tikz[baseline=-.6ex]\draw[sspMeasure,sspPass] (0,0)--(.36,0);\;\textcolor{sspPass}{PASS}\enspace
\tikz[baseline=-.6ex]\draw[sspMeasure,sspViolation] (0,0)--(.36,0);\;\textcolor{sspViolation}{VIOLATION}}\par\vspace{3pt}
\noindent\subfloat[Topology\label{fig:ssp-topology}]{\sspPanel{0}}\hfill%
\subfloat[PASS\label{fig:ssp-pass}]{\sspPanel{1}}\hfill%
\subfloat[VIOLATION\label{fig:ssp-violation}]{\sspPanel{2}}\par\vspace{3pt}
\noindent\subfloat[Shared rectangle records $\tau$\label{fig:ssp-pass-sequence}]{\sspSeqRects}\par\vspace{2pt}
\noindent\subfloat[Support and label-specific constraint records\label{fig:ssp-violation-sequence}]{\sspSeqConstraints}
\end{minipage}
\endgroup

%% file: figs/knowledge_ssp_panels.tex
\begingroup
\captionsetup[subfloat]{farskip=0pt,nearskip=1pt}
\subfloat[Knowledge construction\label{fig:knowledge-construction}]{%
  \includegraphics[width=\columnwidth]{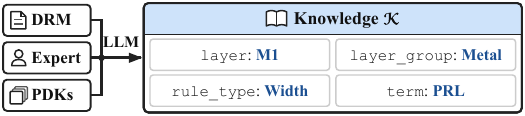}}\par\vspace{2pt}
\subfloat[Rule dependency graph\label{fig:rule-references}]{%
  \includegraphics[width=\columnwidth]{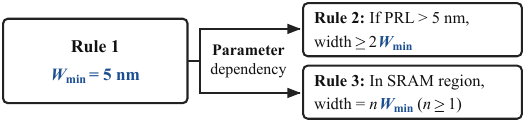}}
\endgroup

%% file: figs/construction_panels.tex
\begingroup
\captionsetup[subfloat]{farskip=0pt,nearskip=2pt,font=footnotesize,justification=centering}
\begin{minipage}{0.86\textwidth}%
\noindent\subfloat[Integer DBU compilation\label{fig:construction-formulation}]{%
  \makebox[0.328\linewidth][c]{\includegraphics[width=0.265\textwidth]{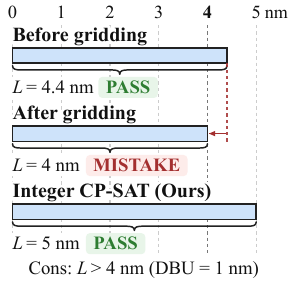}}}\hfill%
\subfloat[Boundary-first slack minimization\label{fig:construction-boundary}]{%
  \makebox[0.328\linewidth][c]{\includegraphics[width=0.265\textwidth]{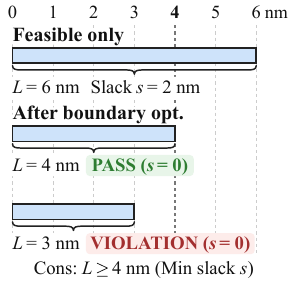}}}\hfill%
\subfloat[Geometric diversification\label{fig:construction-diversification}]{%
  \makebox[0.328\linewidth][c]{\includegraphics[width=0.265\textwidth]{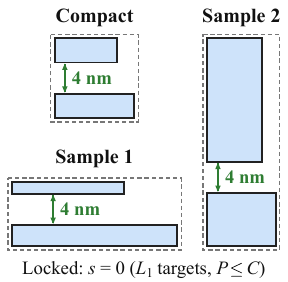}}}%
\end{minipage}
\endgroup

%% file: doc/4_experiment.tex
\section{Experimental Results}
\label{sec:experiment}
We evaluate \tool{ScalePattern} along the four challenges identified in \Cref{sec:intro}: boundary fidelity, token cost, model robustness, and auditability.
After describing the setup (\Cref{subsec:exp-setup}), we report end-to-end results on public ASAP7 (\Cref{subsec:exp-main}) and commercial 14nm (\Cref{subsec:exp-commercial}) benchmarks, examine qualitative auditability (\Cref{subsec:exp-qualitative}), dissect component and prior-design ablations (\Cref{subsec:exp-ablation}), and analyze local scaling, runtime, and cost amortization (\Cref{subsec:exp-scaling}).

\subsection{Experimental Setup and Evaluation Protocol}
\label{subsec:exp-setup}

\begin{table}[t]
    \centering
    \caption{Benchmark dataset characteristics.}
    \label{tab:datasets}
    \begin{tabular}{lcc}
        \toprule
        Characteristic & ASAP7 (Public) & Commercial 14nm \\
        \midrule
        DRM length (pages) & 79 & $>$500 \\
        Evaluated rules & 179 (of 200) & 100 (of $>$2,000) \\
        DBU resolution ($\mathrm{nm}$) & 0.5 & 1.0 \\
        Multi-layer rules & 52.0\% & 92.0\% \\
        Compound-condition rules & 39.7\% & 68.0\% \\
        \bottomrule
    \end{tabular}
\end{table}

\minisection{Benchmarks and signoff decks}
\Cref{tab:datasets} summarizes our two evaluation benchmarks.
The primary public benchmark is the ASAP7 7nm DRM~\cite{clark2016asap7}; excluding 11 rules with specification issues and 10 non-local checks leaves 179 geometric rules.
Because public ASAP7 lacks a runnable Calibre deck for modern signoff flows, experienced DRC engineers independently authored and validated a complete reference deck from the DRM, which will be released alongside our code and benchmark suite upon publication.
To test industrial generalization, we also evaluate 100 hard geometric rules from a confidential commercial 14nm PDK against its production deck.
All layouts are verified offline with Siemens EDA Calibre~\cite{calibre} (v2017.4); only aggregate statistics and anonymized illustrations are reported for the commercial PDK.

\minisection{Compared methods}
We evaluate four LLM backbones: GPT-6.1 Terra (\emph{Terra})~\cite{openai2026gpt61}, GPT-6 Luna (\emph{Luna})~\cite{openai2026gpt6}, DeepSeek-V4.1-Flash-1017 (\emph{DS-Flash})~\cite{deepseek2026v41flash}, and Qwen3.6-35B-A3B (\emph{Qwen3.6})~\cite{qwen2026qwen36}.
For direct-synthesis baselines, we pair Terra and Luna with OpenAI Codex~\cite{openai2026codex} on both PDKs, and open-weight Qwen3.6 with DeepSeek Harness (DSH)~\cite{deepseek2026dsh} on ASAP7.
Each direct baseline receives the DRM text, target rule, and GDS requirements (plus the metal-stack option on commercial 14nm) to generate a per-rule quota of $N=10$ distinct near-boundary layouts (five \textsc{pass}, five \textsc{violation}) within a 900\,s budget.

For \tool{ScalePattern}, offline agents construct $\mathcal{K}$ and $G$ once per PDK without Calibre feedback (\Cref{sec:knowledge}).
Online SSP planning runs on the same backbones with up to two pre-Calibre schema/CP-SAT retries and recursive expansion targeting three topologies per rule.
CP-SAT realization (\Cref{sec:exact-construction}) then generates one compact reference plus $K=10$ random gap-target variants ($K+1$ physical layouts per topology and polarity) at zero extra LLM tokens.
Neither direct baselines nor \tool{ScalePattern} receive Calibre feedback during generation.

\begin{table*}[t]
    \centering
    \caption{End-to-end comparison of direct synthesis (quota $N=10$) and \tool{ScalePattern} (local sampling $K=10$) on the 179 ASAP7 rules ($0.5\,\mathrm{nm}$ DBU, Calibre signoff and 131-rule $\pm 1\,\mathrm{DBU}$ boundary oracle).}
    \label{tab:main-results}
    \setlength{\tabcolsep}{6.5pt}
    \resizebox{\textwidth}{!}{%
    \begin{tabular}{lccccccc}
        \toprule
        Method & Exported & GDS Count & Fidelity ($\uparrow$) & Rule Pass & 0-DBU Bdry. & 5\%-Sep. & Tokens / \\
         & Rules & Valid (All) ($\uparrow$) & \textsc{pass} / \textsc{viol} & $\bar{V}$ ($\uparrow$) & Rate / Tight ($\uparrow$) & GDS / Rule ($\uparrow$) & Valid GDS ($\downarrow$) \\
        \midrule
        Codex (GPT-6.1 Terra) & 179/179 & 1,728 (1,790) & 95.3\% / \textbf{97.8\%} & \textbf{86.0\%} & 28.5\% / \phantom{0}0 & 6.52 & 10.7k \\
        Codex (GPT-6 Luna) & 178/179 & 1,538 (1,766) & 92.3\% / 81.9\% & 50.3\% & 28.7\% / \phantom{0}5 & 6.61 & 15.9k \\
        \tool{ScalePattern} (GPT-6.1 Terra) & 173/179 & 7,868 (8,064) & \textbf{98.4\%} / 96.7\% & 85.5\% & \textbf{79.8\%} / \textbf{46} & 26.48 & 1.45k \\
        \tool{ScalePattern} (DS-Flash) & 176/179 & \textbf{10,064} (10,430) & \textbf{98.4\%} / 94.6\% & 81.6\% & 78.0\% / 38 & \textbf{36.23} & 1.45k \\
        \tool{ScalePattern} (GPT-6 Luna) & 174/179 & 8,715 (9,286) & 94.6\% / 93.1\% & 68.2\% & 77.8\% / 43 & 33.32 & 1.58k \\
        \tool{ScalePattern} (Qwen3.6)$^{\ast}$ & 177/179 & 7,726 (9,986) & 77.2\% / 77.6\% & 31.3\% & 61.0\% / 21 & 31.01 & \textbf{1.35k} \\
        \bottomrule
        \multicolumn{8}{l}{\footnotesize $^{\ast}$We also evaluated direct DSH (Qwen3.6) under the same setting, but all runs failed to export valid layouts.}
    \end{tabular}}
\end{table*}

\begin{figure*}[t]
    \centering
    \includegraphics[width=0.90\textwidth]{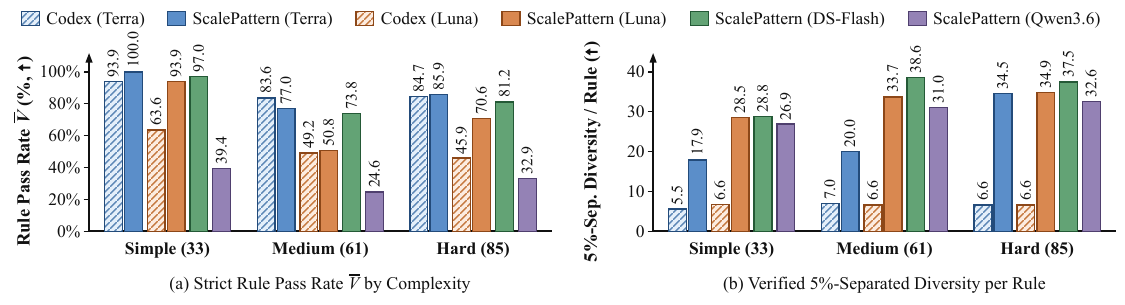}
    \caption{ASAP7 rule-complexity breakdown across Simple (33), Medium (61), and Hard (85) tiers: (a) strict rule-level pass rate $\bar{V}$ and (b) verified-correct 5\%-separated GDS diversity per rule.}
    \label{fig:complexity-breakdown}
\end{figure*}

\begin{table*}[t]
    \centering
    \caption{Aggregate generalization results of direct synthesis (quota $N=10$) and \tool{ScalePattern} (local sampling $K=10$) on 100 hard geometric rules from a confidential commercial 14nm PDK ($1.0\,\mathrm{nm}$ DBU, Calibre signoff).}
    \label{tab:commercial-results}
    \setlength{\tabcolsep}{7.5pt}
    \resizebox{\textwidth}{!}{%
    \begin{tabular}{lcccccc}
        \toprule
        Method & Exported & GDS Count & Fidelity ($\uparrow$) & Rule Pass $\bar{V}$ ($\uparrow$) & 5\%-Sep. & Tokens / \\
         & Rules & Valid (All) ($\uparrow$) & \textsc{pass} / \textsc{viol} & All $|$ Exp. & GDS / Rule ($\uparrow$) & Valid GDS ($\downarrow$) \\
        \midrule
        Codex (GPT-6.1 Terra) & 95/100 & 831 (944) & 94.3\% / 81.8\% & \textbf{63.0\%} $|$ 66.3\% & 5.53 & 17.3k \\
        Codex (GPT-6 Luna) & 100/100 & 730 (990) & 91.1\% / 56.4\% & 37.0\% $|$ 37.0\% & 5.56 & 22.0k \\
        \tool{ScalePattern} (GPT-6.1 Terra) & 76/100 & \textbf{4,086} (4,263) & \textbf{95.6\%} / \textbf{96.2\%} & 60.0\% $|$ \textbf{78.9\%} & \textbf{30.71} & \textbf{1.36k} \\
        \tool{ScalePattern} (GPT-6 Luna) & 85/100 & 3,293 (3,911) & 86.4\% / 80.8\% & 52.0\% $|$ 61.2\% & 22.87 & 2.69k \\
        \bottomrule
    \end{tabular}}
\end{table*}

\minisection{Evaluation protocol and metrics}
Every exported layout is screened for valid, closed, non-self-intersecting grid polygons and checked in single-rule unit mode against its target rule $r$.
Let $\mathcal{L}_r^{y}=\{(L_i,y_i)\in\mathcal{L}_r : y_i=y\}$ denote layouts exported for rule $r$ with intended polarity $y\in\{\textsc{pass},\textsc{violation}\}$.
Over rule set $\mathcal{R}$, we report pooled target-label fidelity $F_y$ and strict rule-level pass rate $\bar{V}$:
\begin{equation}
\begin{aligned}
    F_{y} &= \frac{\sum_{r\in\mathcal{R}}\sum_{(L_i,y_i)\in\mathcal{L}_r^{y}}\mathbf{1}[y_i=y_i^{\mathrm{gt}}]}{\sum_{r\in\mathcal{R}}|\mathcal{L}_r^{y}|}, \\
    \bar{V} &= \frac{1}{|\mathcal{R}|}\sum_{r\in\mathcal{R}} V_r,
\end{aligned}
    \label{eq:eval-metrics}
\end{equation}
where $V_r=1$ iff rule $r$ exports both polarities, yields zero invalid polygon streams, and matches Calibre on every evaluated layout.
Unless noted as a single-pair ablation (one primary \textsc{pass}/\textsc{violation} pair per rule before $K$-variant sampling), $\bar{V}$ evaluates the full exported library.

To audit boundary proximity independently, we build a \emph{Calibre $\pm 1\,\mathrm{DBU}$ boundary oracle} over cleanly perturbable single-threshold rules: 131 of 179 ASAP7 rules (102 linear, 14 area, 15 Euclidean) and 55 of 100 commercial 14nm rules (49 linear, 6 area).
Each bound is shifted one discrete DBU step tighter or looser while keeping its inequality operator.
A matched \textsc{pass} or \textsc{violation} layout is \emph{0-DBU-tight} iff it flips under the tighter or looser deck, respectively.
We report the pooled \emph{0-DBU boundary rate} over matched oracle layouts and the count of \emph{all-tight} rules where every matched layout across both polarities is 0-DBU-tight.

To quantify physical diversity within a canonical topology, we measure normalized Manhattan distance between gap vectors $\mathbf{d}$ and $\mathbf{d}'$:
\begin{equation}
    D(\mathbf{d},\mathbf{d}') = \frac{\|\mathbf{d}-\mathbf{d}'\|_1}{\|\mathbf{d}\|_1 + \|\mathbf{d}'\|_1} \in [0,1].
    \label{eq:gap-distance}
\end{equation}
We apply greedy farthest-point packing at threshold $\delta=0.05$ within each topology group, sum verified-correct representatives across topologies, and average over $|\mathcal{R}|$ to report \emph{5\%-Sep.\ GDS / Rule}, alongside online LLM tokens per valid GDS.

\subsection{End-to-End Evaluation on ASAP7}
\label{subsec:exp-main}

\Cref{tab:main-results} compares all methods on the 179 ASAP7 rules.
With a frontier model, direct synthesis handles small batches well: \emph{Codex (Terra)} exports all 179 rules at 95.3\% \textsc{pass} / 97.8\% \textsc{violation} fidelity and 86.0\% $\bar{V}$.
At library scale, however, \tool{ScalePattern} delivers three decisive advantages.

\minisection{Exact boundary control}
Varying coordinates across ten scripted layouts pulls \emph{Codex (Terra)} down to a 28.5\% 0-DBU boundary rate with zero all-tight rules; \emph{Codex (Luna)} similarly sits at 28.7\% with 5/131 all-tight rules.
By locking optimal integer slack before diversification, \tool{ScalePattern} holds a 77.8\%--79.8\% 0-DBU boundary rate (38--46 all-tight rules) across $4.6\times$--$5.8\times$ more valid layouts on the three stronger backbones.
In particular, \tool{ScalePattern}~(Terra) reaches 98.4\% \textsc{pass} / 96.7\% \textsc{violation} fidelity and maintains 85.5\% $\bar{V}$ over roughly 45 layouts per rule.
Its six unexported rules are explicit planner abstentions on ambiguous checks or length qualifiers exceeding the $1{,}024\,\mathrm{nm}$ ASAP7 frame.

\minisection{Cost and diversity scaling}
Decoupling symbolic planning from CP-SAT cuts per-rule LLM token usage by $1.63\times$ even before local sampling ($63.7\mathrm{k}$ vs.\ $103.7\mathrm{k}$ tokens/rule on Terra).
Local $K=10$ realization then lifts 5\%-separated diversity by $4.1\times$--$5.6\times$ and reduces cost to $1.45\mathrm{k}$ tokens/valid GDS, $7.4\times$ below \emph{Codex (Terra)}'s $10.7\mathrm{k}$.

\minisection{Robustness on mid-tier and open-weight models}
On Luna, direct \emph{Codex (Luna)} emits 14 self-intersecting polygon streams across 7 rules and drops to 81.9\% \textsc{violation} fidelity and 50.3\% $\bar{V}$.
\tool{ScalePattern}~(Luna) eliminates all invalid streams, raises \textsc{violation} fidelity by $+11.2$ points and $\bar{V}$ by $+17.9$ points, and cuts token cost by $10.0\times$.
On open-weight Qwen3.6, direct \emph{DSH (Qwen3.6)} fails to export any valid layout due to repeated tool-parameter and grid errors.
By contrast, \tool{ScalePattern}~(Qwen3.6) exports 177/179 rules (7,726 valid GDS, 61.0\% 0-DBU) at $1.35\mathrm{k}$ tokens/valid GDS.

\minisection{Stratification by rule complexity}
\Cref{fig:complexity-breakdown} partitions the 179 rules into \emph{Simple} (33 single-layer unconditional), \emph{Medium} (61 two-layer or single-condition), and \emph{Hard} (85 multi-layer, boolean-derived, area, diagonal, or cross-rule) tiers.
As complexity grows, \emph{Codex (Luna)} drops monotonically from 63.6\% to 45.9\% $\bar{V}$, whereas \tool{ScalePattern}~(Luna) stays at 70.6\% on \emph{Hard} rules ($+24.7$ points).
\tool{ScalePattern}~(Terra) reaches 100.0\% on \emph{Simple} rules and surpasses \emph{Codex (Terra)} on \emph{Hard} rules (85.9\% vs.\ 84.7\%) with $5.25\times$ higher diversity.

\begin{figure*}[t]
    \centering
    \includegraphics[width=0.76\textwidth]{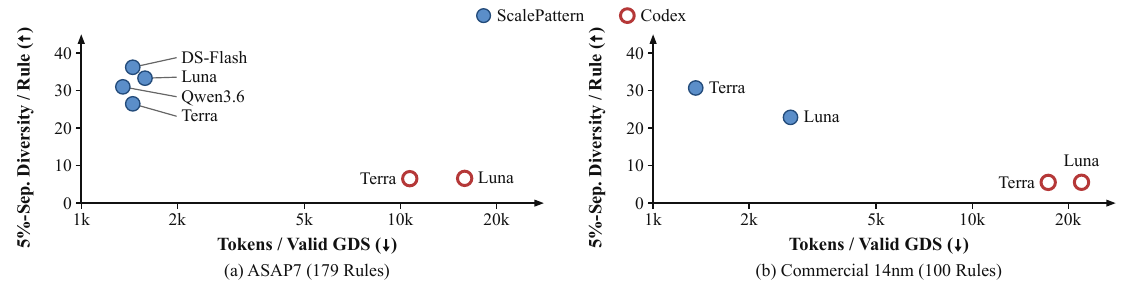}
    \caption{Online token cost vs.\ verified 5\%-separated GDS diversity per rule comparing \tool{ScalePattern} and direct Codex synthesis across (a) ASAP7 (179 rules) and (b) commercial 14nm (100 hard rules).}
    \label{fig:pareto-boundary}
\end{figure*}

\begin{figure*}[t]
    \centering
    \includegraphics[width=0.94\textwidth]{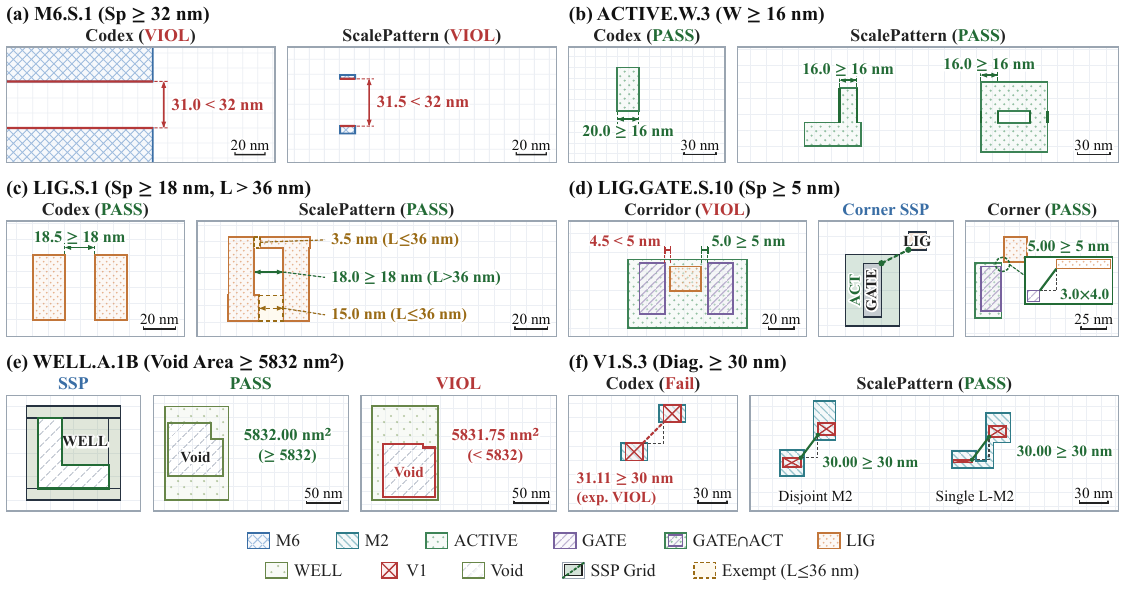}
    \caption{Calibre-verified ASAP7 layouts synthesized by \tool{ScalePattern} across six representative rules and layer stacks, contrasted with direct harness outputs where shown. All coordinates are drawn to scale directly from exported GDS polygons ($0.5\,\mathrm{nm}$ DBU).}
    \label{fig:qualitative-cases}
\end{figure*}

\subsection{Generalization to Commercial 14nm PDK}
\label{subsec:exp-commercial}

\minisection{Accuracy, calibrated abstention, and cost}
\Cref{tab:commercial-results} reports generalization on the 100 hard commercial 14nm rules (92.0\% multi-layer, 68.0\% compound-conditional), with $G$ disabled per our prior study in \Cref{subsec:exp-ablation}.
On Luna, \emph{Codex (Luna)} emits 10 zero-area invalid streams and drops to 56.4\% \textsc{violation} fidelity and 37.0\% $\bar{V}$.
\tool{ScalePattern}~(Luna) removes all invalid streams and wins on every metric: $+24.4$ points in \textsc{violation} fidelity, $+15.0$ points in $\bar{V}$ (61.2\% among exported rules), $4.51\times$ more valid layouts, and $8.15\times$ better token efficiency.

On Terra, \tool{ScalePattern}~(Terra) lifts \textsc{violation} fidelity by $+14.4$ points (96.2\% vs.\ 81.8\%) and reaches 78.9\% pass rate among exported rules (vs.\ 66.3\%), yielding $4.92\times$ more valid layouts and $5.55\times$ higher diversity at $1.36\mathrm{k}$ tokens/valid GDS ($12.7\times$ cheaper than \emph{Codex (Terra)}).
Rather than emitting mislabeled layouts, the planner conservatively abstains on 24 rules with underspecified conditions or unmapped derived layers, flagging them for engineer review.
These abstentions are well-calibrated: when \tool{ScalePattern}~(Luna) attempts 15 of them, its strict $\bar{V}$ falls to 33.3\%.
Across both PDKs, \tool{ScalePattern} consistently defines the upper-left cost--diversity Pareto frontier (\Cref{fig:pareto-boundary}).

\minisection{Boundary accuracy on single-threshold rules}
On the 55 perturbable commercial rules, \tool{ScalePattern}~(Terra) achieves a 77.6\% 0-DBU boundary rate across $K=10$ sampling once intentional non-boundary branches are excluded, matching \emph{Codex (Terra)} (77.9\%) at nearly $5\times$ the valid layout volume.
Those excluded branches stem from compound-conditional topology expansion: 20.5\% are legal exemption waivers (e.g., short-edge or marker waivers) and 4.8\% are zero-separation overlap violations, neither of which flips under nominal threshold shifts.
On the 39 shared rules exported by both methods, single-pair joint accuracy (correct label and 0-DBU) slightly favors \tool{ScalePattern} (71.8\% vs.\ 70.5\%).

\begin{figure*}[t]
    \centering
    \includegraphics[width=0.89\textwidth]{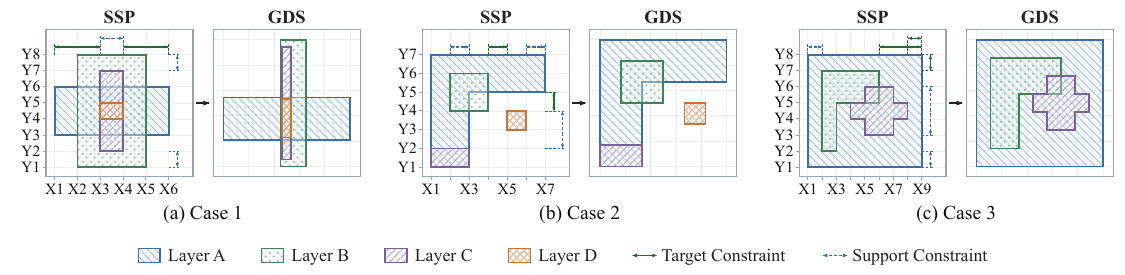}
    \caption{Anonymized multi-layer commercial 14nm cases showing human visual auditability: each panel pairs a coordinate-free symbolic SSP grid ($X_1,\dots,X_m$; $Y_1,\dots,Y_n$) with its normalized $[0,1]\times[0,1]$ Calibre-verified GDS realization (foundry identifiers, layer numbers, and rule texts omitted).}
    \label{fig:commercial-audit}
\end{figure*}

\begin{figure*}[t]
    \centering
    \includegraphics[width=0.89\textwidth]{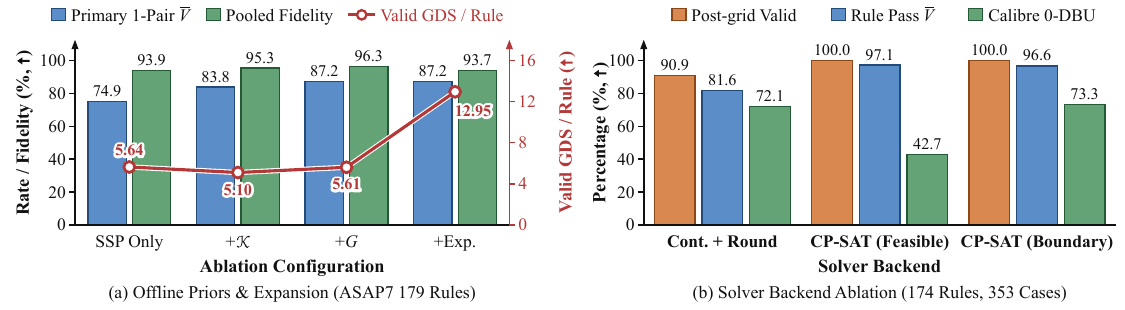}
    \caption{Component ablations on ASAP7: (a) additive offline priors and recursive expansion across all 179 rules (GPT-6 Luna, $K=2$, showing primary 1-pair $\bar{V}$, pooled fidelity, and valid GDS/rule); (b) solver backend ablation on identical SSP candidates (174 rules, 353 solver cases).}
    \label{fig:ablation-duo}
\end{figure*}

\subsection{Qualitative Results and Visual Auditability}
\label{subsec:exp-qualitative}

\minisection{Exact 0-DBU boundary control}
\Cref{fig:qualitative-cases} contrasts Calibre-verified ASAP7 layouts against direct Codex outputs, with exact measurements annotated in each panel.
Whereas direct scripts often drift off grid thresholds or miscompute diagonal distances, integer CP-SAT pins target features directly onto the discrete DBU boundary.
Specifically, \tool{ScalePattern} tightens the \textsc{violation} spacing on \texttt{M6.S.1}~(a) to $31.5\,\mathrm{nm}$ (vs.\ $31.0\,\mathrm{nm}$), resolves an exact $1\,\mathrm{DBU}^2$ non-convex L-void split on \texttt{WELL.A.1B}~(e), and locks two diagonal via topologies on \texttt{V1.S.3}~(f) at $30.00\,\mathrm{nm}$, whereas Codex misplaces its intended \textsc{violation} vias at $31.11\,\mathrm{nm}$ and fails Calibre.

\minisection{Topological and conditional coverage}
Direct scripting typically defaults to simple rectangles, while recursive SSP expansion produces rich non-convex and conditional geometries.
On \texttt{ACTIVE.W.3}~(b), \tool{ScalePattern} generates both T-shaped and ring-with-hole $16.0\,\mathrm{nm}$ boundaries instead of a single $20.0\,\mathrm{nm}$ bar.
On \texttt{LIG.S.1}~(c), stepped 8-vertex polygons jointly exercise the $>36\,\mathrm{nm}$ check and the $\le 36\,\mathrm{nm}$ short-edge exemption missed by plain rectangles; on \texttt{LIG.GATE.S.10}~(d), it constructs both derived-boolean corridors and corners.

\minisection{Visual auditability on commercial 14nm}
Signoff qualification requires engineers to review test patterns before adoption, which is tedious over ad-hoc scripts or raw GDS polygons.
\Cref{fig:commercial-audit} pairs coordinate-free SSP grids beside their normalized $[0,1]^2$ GDS realizations for three anonymized multi-layer commercial 14nm rules.
Because all $K+1$ physical variants share one SSP, an engineer can verify layer overlaps, target versus support constraints, and exemption clauses from a single schematic instead of inspecting every GDS individually.

\subsection{Ablation Studies and Prior Design Insights}
\label{subsec:exp-ablation}

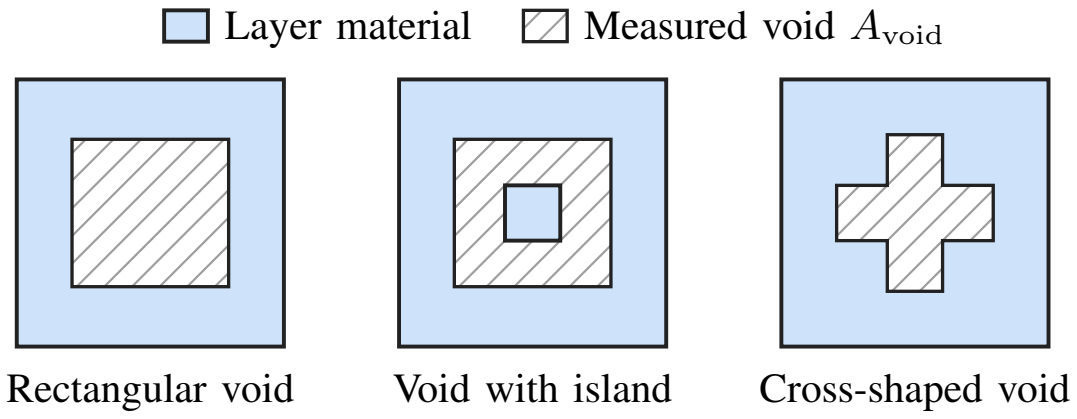
\begin{figure}[t]
    \centering
    \resizebox{0.86\columnwidth}{!}{\input{figs/template_panels}}
    \caption{Illustrative enclosed-area pattern templates evaluated as optional planning scaffolds in our prior-over-constraining study.}
    \label{fig:template-examples}
\end{figure}

\begin{figure*}[t]
    \centering
    \includegraphics[width=0.87\textwidth]{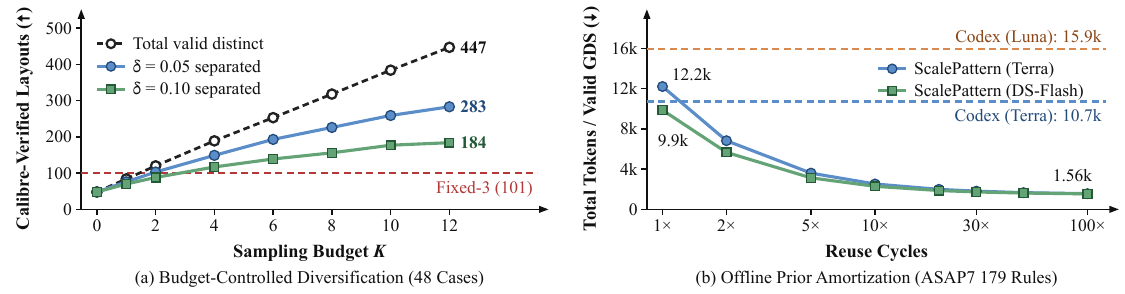}
    \caption{Local scaling and offline cost amortization: (a) Calibre-verified $\delta$-separated diversity vs.\ sampling budget $K$ on 48 ASAP7 solver cases (100\% Calibre fidelity across all settings; CP-SAT zero-slack rises from 66.0\% to 68.9\%); (b) amortized total tokens per valid GDS on ASAP7 including the $84.57\mathrm{M}$-token recorded offline build across reuse cycles.}
    \label{fig:scaling-amortization}
\end{figure*}

\begin{figure*}[t]
    \centering
    \includegraphics[width=0.96\textwidth]{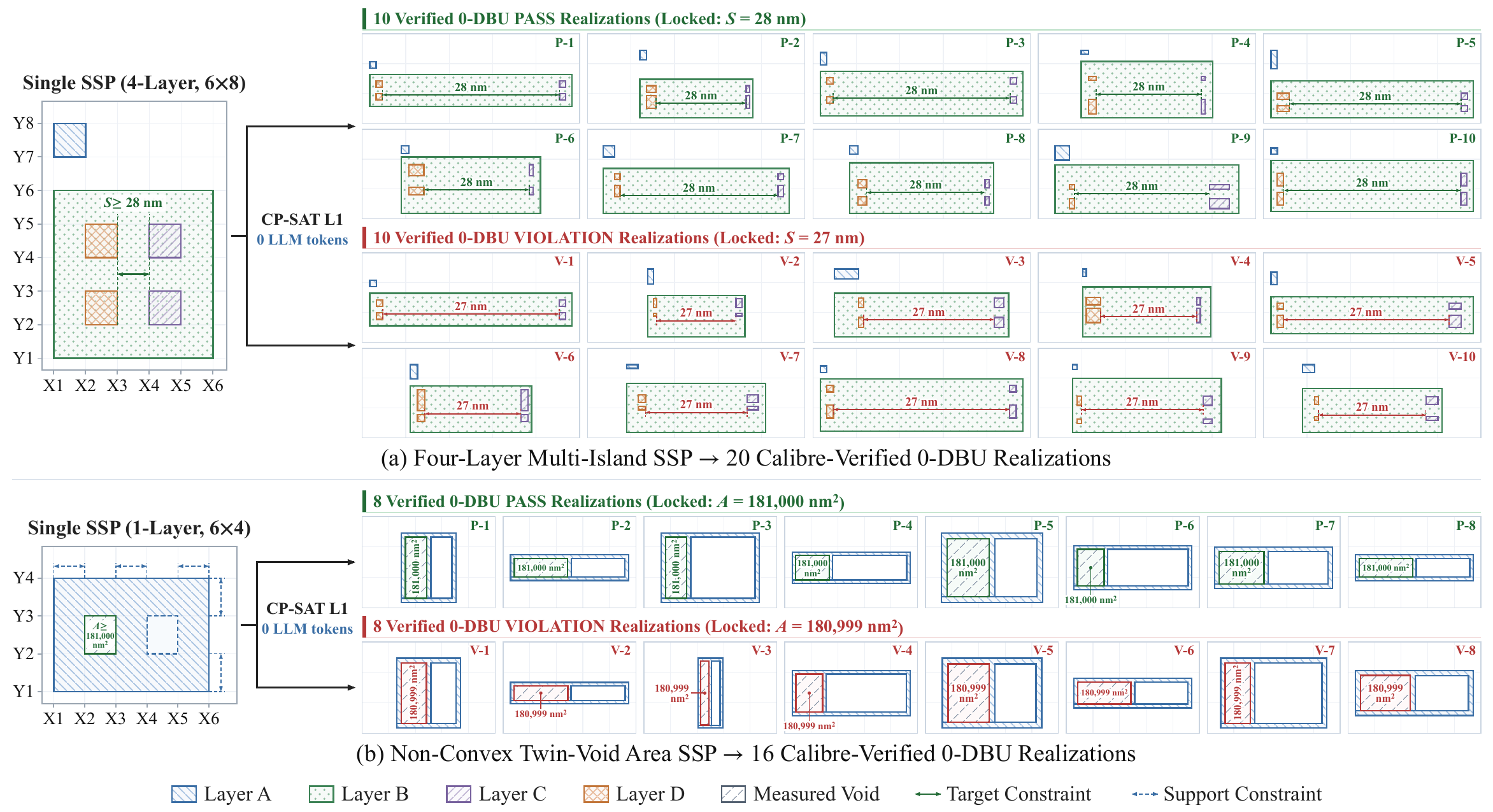}
    \caption{Zero-LLM-cost geometric scalability on two anonymized commercial 14nm rules ($1.0\,\mathrm{nm}$ DBU, aspect-preserving normalized frames with foundry and layer identifiers removed): each single coordinate-free SSP expands via CP-SAT $L_1$ gap-target diversification into (a) 20 Calibre-verified four-layer multi-island layouts holding inter-island spacing locked at $S = 28\,\mathrm{nm}$ (\textsc{pass}) and $S = 27\,\mathrm{nm}$ (\textsc{violation}), and (b) 16 Calibre-verified non-convex twin-void layouts holding measured void area locked at $A = 181{,}000\,\mathrm{nm}^2$ (\textsc{pass}) and $A = 180{,}999\,\mathrm{nm}^2$ (\textsc{violation}).}
    \label{fig:scalability-gallery}
\end{figure*}

\minisection{Offline priors and recursive expansion}
\Cref{fig:ablation-duo}(a) cumulatively enables $\mathcal{K}$, $G$, and recursive expansion across all 179 ASAP7 rules under Luna (zero retries, $K=2$), reporting the single-pair pass rate on one primary pair per rule alongside pooled fidelity and layout count.
Adding $\mathcal{K}$ increases exported rules from 154 to 164 and raises single-pair pass rate from 74.9\% to 83.8\%, while trimming online cost from $34.0\mathrm{k}$ to $31.9\mathrm{k}$ tokens/rule.
Adding $G$ lifts single-pair pass rate to 87.2\% and pooled fidelity to 96.3\%; on the 15 cross-referenced rules, full-library passing rules jump from 1/15 (\emph{SSP Only}) to 9/15 ($+\mathcal{K}$) and 13/15 ($+G$).
Recursive expansion then holds the 87.2\% single-pair pass rate while multiplying verified layouts by $2.31\times$ (5.61 to 12.95 GDS/rule).

\minisection{Integer CP-SAT and boundary-first solving}
Across 353 solver cases from 174 solved ASAP7 rules, \Cref{fig:ablation-duo}(b) compares continuous sequential least squares programming (SLSQP) with post-hoc grid rounding (\emph{Cont.\ + Round}), \emph{CP-SAT (Feasible)} (\Cref{eq:integer-constraint-system}), and \emph{CP-SAT (Boundary)} (\Cref{eq:boundary-objective}).
Post-hoc rounding retains tight boundaries on matched surviving layouts (72.1\% 0-DBU), yet breaks 32/353 target constraints (90.9\% grid validity), pulling $\bar{V}$ down to 81.6\%.
Integer CP-SAT restores 100.0\% grid validity and 96.6\%--97.1\% $\bar{V}$.
Adding boundary-first slack minimization then raises the 0-DBU boundary rate by $+30.6$ percentage points over \emph{CP-SAT (Feasible)} (73.3\% vs.\ 42.7\%) at an average of $0.76\,\mathrm{s}$/rule for compact single-pair solving.

\begin{table}[t]
    \centering
    \caption{Controlled ablations on solver decoupling and pattern templates (GPT-6 Luna).}
    \label{tab:control-ablations}
    \setlength{\tabcolsep}{4.5pt}
    \resizebox{\columnwidth}{!}{%
    \begin{tabular}{llcc}
        \toprule
        Study (Subset) & Variant & Pass Rate $\bar{V}$ ($\uparrow$) & Aux.\ Metric ($\uparrow$) \\
        \midrule
        \multirow{3}{*}{\shortstack[l]{Single-pair ($N{=}2$)\\ASAP7, 179 rules}}
            & Codex & 77.1\% & 59.1\% 0-DBU \\
            & Codex + SSP tool & 69.8\% & 70.7\% 0-DBU \\
            & \tool{ScalePattern} & \textbf{91.6\%} & \textbf{79.4\%} 0-DBU \\
        \midrule
        \multirow{2}{*}{\shortstack[l]{Pattern templates\\ASAP7, 113 shared}}
            & Templates off & \textbf{66.4\%} & \textbf{92.5\%} fid. \\
            & Templates on & 48.7\% & 85.4\% fid. \\
        \midrule
        \multirow{2}{*}{\shortstack[l]{Pattern templates\\Comm.\ 14nm, 50 rules}}
            & Templates off & \textbf{30.0\%} (15/50) & -- \\
            & Templates on & 16.0\% (8/50) & -- \\
        \bottomrule
    \end{tabular}}
\end{table}

\minisection{Decoupling vs.\ tool-augmented direct agents}
Exposing the SSP/CP-SAT compiler as a tool to \emph{Codex (Luna)} (without $\mathcal{K}$ or $G$) lifts its 0-DBU rate from 59.1\% to 70.7\%, but reduces exported rules to 170/179 and pass rate to 69.8\% at $133.6\mathrm{k}$ tokens/valid GDS (\Cref{tab:control-ablations}).
It trails both unaugmented \emph{Codex (Luna)} (77.1\%) and two-retry \tool{ScalePattern}~(Luna) (91.6\%, 79.4\% 0-DBU), showing that solver access alone cannot replace structured priors and clean decoupling.

\minisection{When offline priors over-constrain planning}
Controlled ablations reveal two practical limits of offline priors.
First, conditioning planning on rigid 12-category pattern templates, such as the void archetypes in \Cref{fig:template-examples}, consistently degrades accuracy (\Cref{tab:control-ablations}), dropping $\bar{V}$ by 17.7 points on the 113 zero-retry ASAP7 rules and from 15/50 to 8/50 on the 50-rule commercial control ($G$ on).
Fixed archetypes bias planners away from rule-specific shapes like the L-void in \Cref{fig:qualitative-cases}(e).
Second, on the $>500$-page commercial manual, automatic edge extraction in $G$ introduces spurious cross-rule links, lowering $\bar{V}$ on the same 50-rule control from 19/50 (38.0\%, $G$ off) to 15/50 (30.0\%, $G$ on); we therefore disable $G$ in \Cref{tab:commercial-results}.
Accordingly, structured knowledge $\mathcal{K}$ transfers reliably across PDKs, $G$ should be enabled selectively, and rigid template libraries are best omitted.

\subsection{Diversification, Scaling, and Amortization}
\label{subsec:exp-scaling}

\minisection{Geometric diversification and local scaling}
We evaluate $L_1$ gap-target projection (\Cref{eq:geometric-objectives}) on 48 ASAP7 solver cases (24 rules, two polarities) in \Cref{fig:scaling-amortization}(a), where every setting maintains 100.0\% Calibre fidelity.
At equal three-slot budget ($K=2$, one compact reference plus two variants), random gap targets yield more valid layouts than fixed aspect-ratio extremes (120 vs.\ 106).
Increasing $K$ to 12 smoothly scales output to 447 valid layouts ($4.22\times$) and 283 $\delta=0.05$ representatives ($2.80\times$).

Across both full PDKs and all backbones, raising $K$ from 2 to 10 expands verified library volume by $3.3\times$--$3.6\times$ at zero extra LLM tokens while keeping $\bar{V}$ and 0-DBU boundary rate nearly invariant.
\Cref{fig:scalability-gallery} visualizes this scaling directly: two commercial 14nm SSPs expand into 36 Calibre-verified, 0-DBU-tight layouts spanning wide variations in aspect ratios, island proportions, and non-convex voids.

\minisection{Wall-clock runtime}
Across 45--60 realized layouts per rule on ASAP7, \tool{ScalePattern} spends 5.0--5.4\,s of LLM planning per valid GDS on the three stronger models (19.2\,s on Qwen3.6), $2.7\times$--$3.1\times$ faster than direct Codex (13.8--16.4\,s/GDS).
Local $K=10$ CP-SAT diversification adds 3.8--11.3 parallelizable CPU worker-seconds per valid GDS.

\minisection{Offline prior amortization}
Constructing ASAP7's dependency graph $G$ and offline preprocessing consumes $84.57\mathrm{M}$ tokens once, then amortizes across online backbones, sampling budgets, and deck regression cycles.
In \Cref{fig:scaling-amortization}(b), total amortized cost per valid GDS breaks even with \emph{Codex (Terra)} ($10.7\mathrm{k}$) within 1--2 reuse cycles and converges to $1.56\mathrm{k}$ ($6.9\times$ cheaper) by $100\times$ cycles.

%% file: figs/template_panels.tex
\begingroup%
\providecolor{sspBlue}{RGB}{206,227,250}%
\providecolor{sspDark}{RGB}{34,34,34}%
\tikzset{%
  enclosedMaterial/.style={fill=sspBlue,draw=sspDark,line width=.85pt},%
  enclosedVoidBoundary/.style={draw=sspDark,line width=.72pt}%
}%
\newcommand{\sspHatchedVoid}[1]{%
  \fill[white] #1;%
  \begin{scope}%
    \clip #1;%
    \foreach \stripe in {-54,-48,...,54}{%
      \draw[black!38,line width=.48pt] (\stripe,58)--({\stripe+58},0);}%
  \end{scope}%
  \draw[enclosedVoidBoundary] #1;}%
\begin{tikzpicture}[x=1pt,y=-1pt,font=\small]
  \path[use as bounding box] (1,2.5) rectangle (251,92.5);
  \draw[enclosedMaterial] (46,5) rectangle (55.5,11.8);
  \node[anchor=base west,inner sep=0pt,font=\small] at (59,11.2) {Layer material};
  \begin{scope}[shift={(124,5)}]
    \sspHatchedVoid{(0,0) rectangle (9.5,6.8)}
  \end{scope}
  \node[anchor=base west,inner sep=0pt,font=\small] at (137,11.2) {Measured void $A_{\mathrm{void}}$};

  \def\sspRectangularVoid{(12,13) rectangle (46,45)}
  \begin{scope}[shift={(14,20)}]
    \draw[enclosedMaterial] (0,0) rectangle (58,58);
    \sspHatchedVoid{\sspRectangularVoid}
  \end{scope}
  \begin{scope}[shift={(97,20)}]
    \draw[enclosedMaterial] (0,0) rectangle (58,58);
    \sspHatchedVoid{\sspRectangularVoid}
    \draw[enclosedMaterial] (23,23) rectangle (35,35);
  \end{scope}
  \begin{scope}[shift={(180,20)}]
    \draw[enclosedMaterial] (0,0) rectangle (58,58);
    \sspHatchedVoid{(23,12)--(35,12)--(35,23)--(46,23)--(46,35)--(35,35)
      --(35,46)--(23,46)--(23,35)--(12,35)--(12,23)--(23,23)--cycle}
  \end{scope}

  \node[anchor=base,inner sep=0pt] at (43,90) {Rectangular void};
  \node[anchor=base,inner sep=0pt] at (126,90) {Void with island};
  \node[anchor=base,inner sep=0pt] at (209,90) {Cross-shaped void};
\end{tikzpicture}%
\endgroup%

%% file: doc/5_conclusion.tex
\section{Conclusion}
\label{sec:conclusion}
This paper presented \tool{ScalePattern}, a framework that compiles natural-language DRMs into diverse, boundary-proximate, rule-labeled GDS test libraries.
Built around SSP, \tool{ScalePattern} decouples knowledge-grounded LLM topological planning from exact integer CP-SAT realization on the discrete DBU grid, combining boundary-first slack minimization with zero-LLM-cost geometric diversification.

Across 179 ASAP7 7nm rules and 100 hard commercial 14nm rules, \tool{ScalePattern} produces 7,726--10,064 verified ASAP7 layouts and 3,293--4,086 commercial 14nm layouts with zero invalid streams, sustaining a 77.8\%--79.8\% ASAP7 Calibre 0-DBU boundary rate on the three stronger models (61.0\% on Qwen3.6, which exports 177/179 rules despite failing direct synthesis) while cutting online token cost per valid GDS by $7.4\times$--$12.7\times$ and offering a visually auditable symbolic grid.
Future work will investigate multi-rule coupled pattern synthesis, non-Manhattan geometries including $45^\circ$ and arbitrary-angle edges, and adaptive solver-horizon and cross-rule graph refinement for large industrial DRMs.

%% file: main.bbl
\begin{thebibliography}{10}
\providecommand{\url}[1]{#1}
\csname url@samestyle\endcsname
\providecommand{\newblock}{\relax}
\providecommand{\bibinfo}[2]{#2}
\providecommand{\BIBentrySTDinterwordspacing}{\spaceskip=0pt\relax}
\providecommand{\BIBentryALTinterwordstretchfactor}{4}
\providecommand{\BIBentryALTinterwordspacing}{\spaceskip=\fontdimen2\font plus
\BIBentryALTinterwordstretchfactor\fontdimen3\font minus
  \fontdimen4\font\relax}
\providecommand{\BIBforeignlanguage}[2]{{%
\expandafter\ifx\csname l@#1\endcsname\relax
\typeout{** WARNING: IEEEtran.bst: No hyphenation pattern has been}%
\typeout{** loaded for the language `#1'. Using the pattern for}%
\typeout{** the default language instead.}%
\else
\language=\csname l@#1\endcsname
\fi
#2}}
\providecommand{\BIBdecl}{\relax}
\BIBdecl

\bibitem{tabery2017lithography}
C.~Tabery, J.~Ye, Y.~Zou, V.~Arnoux, P.~Raghavan, R.-H. Kim, M.~C{\^o}t{\'e},
  L.~Mattii, Y.-C. Lai, and P.~Hurat, ``In-design and signoff lithography
  physical analysis for 7/5 nm,'' in \emph{Optical Microlithography XXX}, ser.
  Proc. SPIE, vol. 10147.\hskip 1em plus 0.5em minus 0.4em\relax SPIE, 2017, p.
  1014705.

\bibitem{tantawy2015parameterized}
M.~Tantawy, R.~Guindi, M.~Dessouky, and M.~Al-Imam, ``Parameterized test
  patterns methodology for layout design rule checking verification,'' in
  \emph{Proc. ICECS}, 2015, pp. 588--591.

\bibitem{liang2022drv}
R.~Liang, H.~Xiang, D.~Pandey, L.~N. Reddy, S.~Ramji, G.-J. Nam, and J.~Hu,
  ``Design rule violation prediction at sub-10-nm process nodes using
  customized convolutional networks,'' \emph{IEEE Trans. Comput.-Aided Design
  Integr. Circuits Syst.}, vol.~41, no.~10, pp. 3503--3514, 2022.

\bibitem{kahng2024tomography}
A.~B. Kahng, S.~Kundu, and D.~Yoon, ``Placement tomography-based routing
  blockage generation for {DRV} hotspot mitigation,'' in \emph{Proc. ICCAD},
  2024, pp. 188:1--188:9.

\bibitem{zhou2024e2echeck}
Y.~Zhou, Z.~Wang, and C.~Wang, ``{E2E-Check}: End to end {GPU}-accelerated
  design rule checking with novel mask boolean algorithms,'' in \emph{Proc.
  ASP-DAC}, 2024, pp. 380--385.

\bibitem{bhawnani2016verifying}
I.~M. Bhawnani, E.~Demircan, D.~Prasad, D.~M. Reber, D.~E. Smeltzer, and K.~J.
  Danti, ``Method for verifying design rule checks,'' U.S. Patent Application
  US20160283642A1, 2016.

\bibitem{alam2023drdebug}
I.~Alam, T.~Li, S.~Brock, and P.~Gupta, ``{DRDebug}: Automated design rule
  debugging,'' \emph{IEEE Trans. Comput.-Aided Design Integr. Circuits Syst.},
  vol.~42, no.~2, pp. 606--615, 2023.

\bibitem{reddy2018enhanced}
G.~R. Reddy, C.~Xanthopoulos, and Y.~Makris, ``Enhanced hotspot detection
  through synthetic pattern generation and design of experiments,'' in
  \emph{Proc. VTS}, 2018, pp. 1--6.

\bibitem{reddy2021improving}
------, ``On improving hotspot detection through synthetic pattern-based
  database enhancement,'' \emph{IEEE Trans. Comput.-Aided Design Integr.
  Circuits Syst.}, vol.~40, no.~12, pp. 2522--2527, 2021.

\bibitem{kabeel2023qualification}
A.~Kabeel, S.~Kim, Y.~G. Park, D.~Kim, J.~Kwan, S.~Rizk, K.~Madkour, M.~Shafee,
  and J.~Kim, ``Design rule manual and {DRC} code qualification flows empowered
  by high coverage synthetic layouts generation,'' in \emph{DTCO and
  Computational Patterning II}, ser. Proc. SPIE, vol. 12495.\hskip 1em plus
  0.5em minus 0.4em\relax SPIE, 2023, pp. 415--428.

\bibitem{yang2019deepattern}
H.~Yang, P.~Pathak, F.~Gennari, Y.-C. Lai, and B.~Yu, ``{DeePattern}: Layout
  pattern generation with transforming convolutional auto-encoder,'' in
  \emph{Proc. DAC}, 2019, pp. 148:1--148:6.

\bibitem{zhang2020layout}
X.~Zhang, J.~P. Shiely, and E.~F.~Y. Young, ``Layout pattern generation and
  legalization with generative learning models,'' in \emph{Proc. ICCAD}, 2020,
  pp. 32:1--32:9.

\bibitem{wen2022layoutransformer}
L.~Wen, Y.~Zhu, L.~Ye, G.~Chen, B.~Yu, J.~Liu, and C.~Xu, ``{LayouTransformer}:
  Generating layout patterns with transformer via sequential pattern
  modeling,'' in \emph{Proc. ICCAD}, 2022, pp. 124:1--124:9.

\bibitem{wang2023diffpattern}
Z.~Wang, Y.~Shen, W.~Zhao, Y.~Bai, G.~Chen, F.~Farnia, and B.~Yu,
  ``{DiffPattern}: Layout pattern generation via discrete diffusion,'' in
  \emph{Proc. DAC}, 2023, pp. 1--6.

\bibitem{liu2023adversarial}
M.~Liu, H.~Yang, B.~Khailany, and H.~Ren, ``An adversarial active
  sampling-based data augmentation framework for {AI}-assisted lithography
  modeling,'' in \emph{Proc. ICCAD}, 2023, pp. 1--9.

\bibitem{mahmoud2024synthetic}
A.~Mahmoud, M.~W. El-Kharashi, and C.~Salama, ``Generating synthetic layout
  test patterns using deep learning,'' \emph{J. Electron. Test.}, vol.~40,
  no.~5, pp. 603--614, 2024.

\bibitem{wang2025diffpatternflex}
Z.~Wang, W.~Zhao, Y.~Shen, Y.~Bai, G.~Chen, F.~Farnia, and B.~Yu,
  ``{DiffPattern-Flex}: Efficient layout pattern generation via discrete
  diffusion,'' \emph{IEEE Trans. Comput.-Aided Design Integr. Circuits Syst.},
  vol.~44, no.~12, pp. 4679--4690, 2025.

\bibitem{zhou2025patternpaint}
G.~Zhou, B.~Korrapati, G.~R. Reddy, C.-C. Chang, J.~Pan, J.~Hu, Y.~Chen, and
  D.~G. Thakurta, ``{PatternPaint}: Practical layout pattern generation using
  diffusion-based inpainting,'' in \emph{Proc. DAC}, 2025, pp. 1--7.

\bibitem{chang2026drcgen}
S.~Chang, Y.~Dong, H.~Lu, Y.~Wu, J.~Chen, J.~Yu, and K.~Wang, ``{DRCGen}: A
  controllable {DRC} violation case generator with cross-{PDK} transferability
  for rule-deck and tool validation,'' in \emph{Proc. DAC}, 2026, pp.
  366:1--366:7.

\bibitem{wu2024chateda}
H.~Wu, Z.~He, X.~Zhang, X.~Yao, S.~Zheng, H.~Zheng, and B.~Yu, ``{ChatEDA}: A
  large language model powered autonomous agent for {EDA},'' \emph{IEEE Trans.
  Comput.-Aided Design Integr. Circuits Syst.}, vol.~43, no.~10, pp.
  3184--3197, 2024.

\bibitem{pu2025rageda}
Y.~Pu, Z.~He, Y.~Jiang, T.~Qiu, H.~Wu, Q.~Sun, C.~Zhuo, and B.~Yu, ``Customized
  retrieval augmented generation and benchmarking for {EDA} tool documentation
  {QA},'' \emph{IEEE Trans. Comput.-Aided Design Integr. Circuits Syst.},
  vol.~44, no.~12, pp. 4615--4628, 2025.

\bibitem{chen2024llmhd}
Y.~Chen, Y.~Wu, J.~Wang, T.~Wu, X.~He, J.~Yu, and H.~Geng, ``{LLM-HD}: Layout
  language model for hotspot detection with {GDS} semantic encoding,'' in
  \emph{Proc. DAC}, 2024, pp. 121:1--121:6.

\bibitem{li2025llmsraf}
T.~Li, Z.~Tang, T.~Wu, B.~Yu, J.~Yu, and H.~Geng, ``{LLM-SRAF}: Sub-resolution
  assist feature generation using large language model,'' in \emph{Proc. DATE},
  2025, pp. 1--7.

\bibitem{wang2024chatpattern}
Z.~Wang, Y.~Shen, X.~Yao, W.~Zhao, Y.~Bai, F.~Farnia, and B.~Yu,
  ``{ChatPattern}: Layout pattern customization via natural language,'' in
  \emph{Proc. DAC}, 2024, pp. 87:1--87:6.

\bibitem{ho2026scale}
C.-T. Ho, H.~Yang, G.~Zhou, Y.~Nishi, Y.~Li, W.~Turner, C.~Yu, Y.~Chen, and
  B.~Khailany, ``{SCALE}: Self-supervised constraint-aware layout generation
  for local {P\&R} {DRV} fixing at advanced nodes,'' \emph{arXiv preprint
  arXiv:2607.21850}, 2026.

\bibitem{chang2025drccoder}
C.-C. Chang, C.-T. Ho, Y.~Li, Y.~Chen, and H.~Ren, ``{DRC-Coder}: Automated
  {DRC} checker code generation using {LLM} autonomous agent,'' in \emph{Proc.
  ISPD}, 2025, pp. 143--151.

\bibitem{kim2026rule2drc}
J.~Kim, J.~Byun, D.~Hwang, S.-J. Park, and H.~O. Song, ``{Rule2DRC}:
  Benchmarking {LLM} agents for {DRC} script synthesis with execution-guided
  test generation,'' in \emph{Proc. ICML}, ser. PMLR, vol. 306, 2026, pp.
  {57\,197}--{57\,224}.

\bibitem{gennari2014topology}
F.~E. Gennari and Y.-C. Lai, ``Topology design using squish patterns,'' Sep.
  2014, {U.S.} Patent 8,832,621.

\bibitem{yang2019adaptive}
H.~Yang, P.~Pathak, F.~Gennari, Y.-C. Lai, and B.~Yu, ``Detecting multi-layer
  layout hotspots with adaptive squish patterns,'' in \emph{Proc. ASP-DAC},
  2019, pp. 299--304.

\bibitem{chen2025rdfa}
Q.~Chen, Y.~Deng, Q.~Wu, and Z.~Di, ``An {r-DFA}-based layout pattern match
  method supporting fuzzy matching,'' \emph{IEEE Trans. Comput.-Aided Design
  Integr. Circuits Syst.}, vol.~44, no.~10, pp. 3938--3947, 2025.

\bibitem{lee1987vlsi}
J.-F. Lee and D.~T. Tang, ``{VLSI} layout compaction with grid and mixed
  constraints,'' \emph{IEEE Trans. Comput.-Aided Design Integr. Circuits
  Syst.}, vol.~6, no.~5, pp. 903--910, 1987.

\bibitem{lee2021spr}
D.~Lee, D.~Park, C.-T. Ho, I.~Kang, H.~Kim, S.~Gao, B.~Lin, and C.-K. Cheng,
  ``{SP\&R}: {SMT}-based simultaneous place-and-route for standard cell
  synthesis of advanced nodes,'' \emph{IEEE Trans. Comput.-Aided Design Integr.
  Circuits Syst.}, vol.~40, no.~10, pp. 2142--2155, 2021.

\bibitem{cho2024standard}
H.~Cho, H.~Seo, S.~Chung, K.-M. Choi, and T.~Kim, ``Standard cell layout
  generator amenable to design technology co-optimization in advanced process
  nodes,'' in \emph{Proc. DATE}, 2024, pp. 1--6.

\bibitem{ortools}
L.~Perron and V.~Furnon, ``{OR-Tools},''
  \url{https://developers.google.com/optimization/}, 2026.

\bibitem{clark2016asap7}
L.~T. Clark, V.~Vashishtha, L.~Shifren, A.~Gujja, S.~Sinha, B.~Cline,
  C.~Ramamurthy, and G.~Yeric, ``{ASAP7}: A 7-nm {FinFET} predictive process
  design kit,'' \emph{Microelectron. J.}, vol.~53, pp. 105--115, 2016.

\bibitem{calibre}
{Siemens Digital Industries Software}, ``{Calibre} {nmDRC},''
  \url{https://www.siemens.com/en-us/products/ic/calibre-design/physical-verification/design-rule-checking/},
  2026.

\bibitem{openai2026gpt61}
{OpenAI}, ``Introducing {GPT-6.1} {Terra},''
  \url{https://openai.com/index/introducing-gpt-6-1-terra/}, 2026.

\bibitem{openai2026gpt6}
------, ``Introducing {GPT-6} {Sol} and {Luna},''
  \url{https://openai.com/index/introducing-gpt-6-sol-and-luna/}, 2026.

\bibitem{deepseek2026v41flash}
{DeepSeek-AI}, ``{DeepSeek-V4.1-Flash}: Pushing the limits of {KV} cache
  compression,'' \emph{arXiv preprint arXiv:2609.19969}, 2026.

\bibitem{qwen2026qwen36}
{Qwen Team}, ``{Qwen3.6-35B-A3B},''
  \url{https://huggingface.co/Qwen/Qwen3.6-35B-A3B}, 2026.

\bibitem{openai2026codex}
{OpenAI}, ``{Codex} {CLI},'' \url{https://github.com/openai/codex}, 2026.

\bibitem{deepseek2026dsh}
{DeepSeek-AI}, ``{DeepSeek Harness},''
  \url{https://github.com/deepseek-ai/deepseek-harness}, 2026.

\end{thebibliography}
